\documentclass[aps,prx,reprint,superscriptaddress,longbibliography]{revtex4-2}

\usepackage{iftex}
\ifLuaTeX\usepackage{luatexja}\fi

\usepackage{amsmath,amssymb,amsfonts,amsthm,mathtools,bm}
\usepackage{graphicx}
\usepackage{xcolor}
\providecommand{\bibfeedbackchange}[1]{#1}
\usepackage[colorlinks=true,linkcolor=blue,citecolor=blue,urlcolor=blue]{hyperref}

\theoremstyle{definition}
\newtheorem{theorem}{Theorem}%
\newtheorem{corollary}{Corollary}
\newtheorem{proposition}{Proposition}

\newcommand{\rev}{\mathrm{rev}}
\newcommand{\dd}{\mathrm{d}}

\newcommand{\kB}{k_\mathrm{B}}

\allowdisplaybreaks[1]

\begin{document}

\title{Curvature-Based Upper Bounds on Excess Entropy Production Rates under Time-Dependent Protocols}

\author{Rihito Nagase}
\affiliation{Department of Applied Physics, The University of Tokyo, 7-3-1 Hongo, Bunkyo-ku, Tokyo 113-8656, Japan}

\author{Shoki Sugimoto}
\affiliation{Department of Applied Physics, The University of Tokyo, 7-3-1 Hongo, Bunkyo-ku, Tokyo 113-8656, Japan}
\affiliation{{Nonequilibrium Quantum Statistical Mechanics RIKEN Hakubi Research Team, RIKEN Pioneering Research Institute (PRI), Wako, Saitama 351-0198, Japan}}

\author{Asuka Takatsu}
\affiliation{Graduate School of Mathematical Sciences, The University of Tokyo, 3-8-1 Komaba, Meguro-ku, Tokyo 153-8914, Japan}
\affiliation{RIKEN Center for Advanced Intelligence Project (AIP), 1-4-1 Nihonbashi, Chuo-ku, Tokyo 103-0027, Japan}

\author{Takahiro Sagawa}
\affiliation{Department of Applied Physics, The University of Tokyo, 7-3-1 Hongo, Bunkyo-ku, Tokyo 113-8656, Japan}
\affiliation{Quantum-Phase Electronics Center (QPEC), The University of Tokyo, 7-3-1 Hongo, Bunkyo-ku, Tokyo 113-8656, Japan}
\affiliation{Inamori Research Institute for Science (InaRIS), Kyoto-shi, Kyoto 600-8411, Japan}

\begin{abstract}
Quantifying the time evolution of dissipation and its relaxation time scales in nonequilibrium processes is a fundamental problem in stochastic thermodynamics.
For overdamped Langevin systems driven by time-dependent forces, we derive an upper bound on the Maes--Neto{\v{c}}n{\'y} excess entropy production rate (MN excess EPR) and evaluate its relaxation time scale.
The relaxation time scale is governed by a uniform lower bound $\kappa>0$ on the Bakry--{\'E}mery curvature, a geometric property of the force.
For time-independent forces, the MN excess EPR has an upper bound that decays exponentially at a rate $2\kappa$.
For time-dependent forces, the initial contribution and each contribution from past driving decay at the same rate $2\kappa$ in the upper bound.
These bounds {can be regarded as} a thermodynamic interpretation of Wasserstein contraction in optimal transport theory.
These results provide a theoretical basis for studying the relaxation and control of nonequilibrium processes.
\end{abstract}

\maketitle

\section{Introduction}\label{sec:intro}

Characterizing relaxation phenomena is an important problem in nonequilibrium physics~\cite{Onsager1931I,Kubo1957,DechantGarnierBrunSasa2023CorrelationTimes}.
From a thermodynamic perspective, the dissipation associated with relaxation is of particular interest~\cite{GeQian2010,ShiraishiSaito2019ThermalRelaxation,OhgaIto2024TiltedEquilibrium}{, as it serves as a thermodynamic cost of operations} such as state preparation~\cite{MartinezEtAl2016ESE,RosalesCabaraEtAl2020}, particle transport~\cite{LoosEtAl2024OptimalControl,OikawaEtAl2025}, and transitions between steady states~\cite{ZulkowskiSivakDeWeese2013,MonterLoosBechinger2025}{. To reduce this cost,} it is important to understand how dissipation changes during relaxation and external driving, and how the relaxation time scales are related to the system properties and the driving protocol.\par

The entropy production rate (EPR), defined as the rate of the entropy change of the combined system and bath, is an important quantitative measure of dissipation in stochastic thermodynamics~\cite{Sekimoto1998,Seifert2005,Seifert2012,VanDenBroeckEsposito2015,Jarzynski2011}.
The time evolution and relaxation time scales of the EPR have been studied under specific conditions, such as near equilibrium~\cite{GlansdorffPrigogine1954,Polettini2011,ForastiereRaoEsposito2022,MaesNetocny2015}, or for specific models, including those with harmonic potentials~\cite{CocconiEtAl2020ExactlySolvable,Giordano2021EntropyOnsagerRelaxation,LeeEtAl2023Multidimensional,DechantSasaIto2022PRE,DechantSasaIto2022PRR}.
However, for systems far from equilibrium under arbitrary time-dependent driving, it is not obvious which physical properties and conditions govern the time evolution of the EPR and its relaxation time scales.

To evaluate the EPR in general relaxation processes, including those toward nonequilibrium steady states, it is useful to apply the excess-housekeeping decomposition~\cite{OonoPaniconi1998,HatanoSasa2001,SpeckSeifert2005}.
This decomposition separates the excess EPR, which describes relaxation~\cite{NagaseSugimotoSagawa2026}, from the housekeeping EPR, which quantifies the dissipation required to maintain a nonequilibrium steady state.
In the Maes--Neto{\v{c}}n{\'y} (MN) formulation~\cite{MaesNetocny2014}, the excess EPR (MN excess EPR) can be interpreted as the minimum EPR required to realize a given time evolution~\cite{DechantSasaIto2022PRE} and thus admits a simple geometric representation based on optimal transport theory~\cite{DechantSasaIto2022PRR,Ito2024}.
The MN excess EPR should therefore provide a useful theoretical tool for evaluating the magnitude and time scale of dissipation in general relaxation processes.\par

\begin{figure*}[t]
    \centering
    \includegraphics[width=0.8\textwidth]{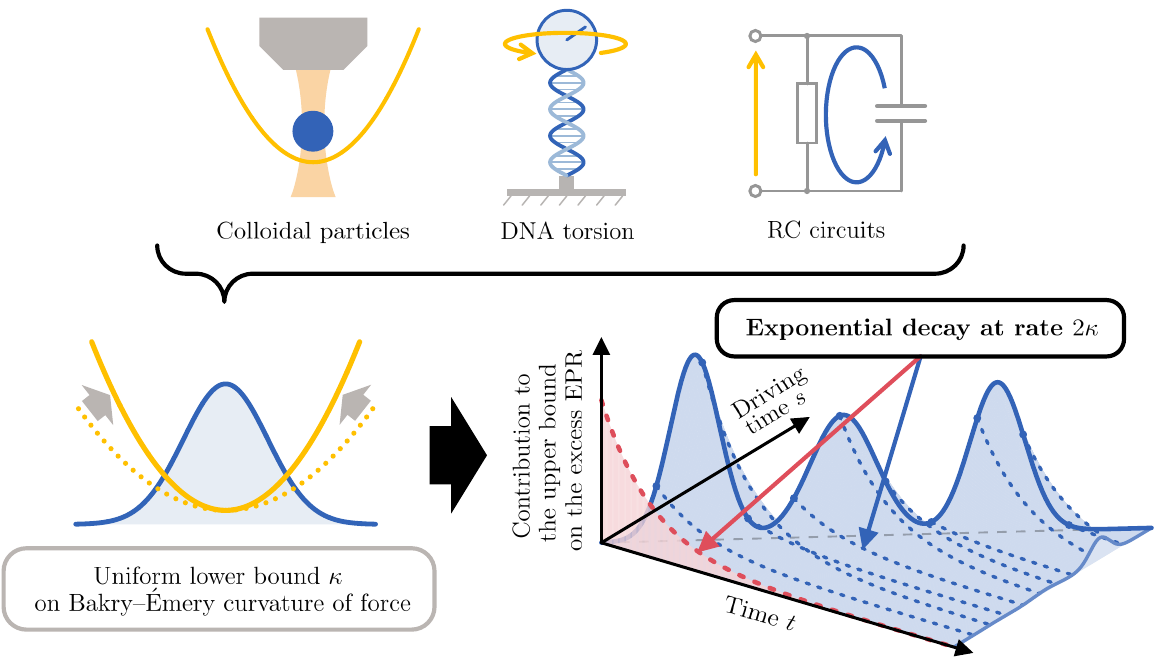}
    \caption{
        Schematic illustration of our main result.
        Top: schematic illustrations of experimental systems to which our results apply.
        Bottom left: schematic illustration of a lower bound on the Bakry--{\'E}mery curvature. The blue curve represents the probability distribution of the system.
        {The yellow solid curve represents the potential, and the yellow dotted curve corresponds to the uniform curvature lower bound $\kappa>0$.}
        {Bottom right: contributions to the upper bound on the MN excess EPR. The height at $(t,s)$ represents the contribution from driving at time $s$ to the upper bound at time $t$.}
        Red and blue denote the initial contribution and the contributions from past driving, respectively.
        {Dashed lines show these contributions.}
        {Each contribution to the upper bound decays with $t$ at rate $2\kappa$, and their sum bounds the MN excess EPR from above.}
    }
    \label{fig:intro}
\end{figure*}

{
{In this study, we present an upper bound that characterizes the magnitude and relaxation time scale of the MN excess EPR in overdamped Langevin systems, including those with nonconservative forces, under arbitrary time-dependent driving.}
The time scale is governed by the Bakry--{\'E}mery curvature, which describes how strongly the force contracts distances between points~\cite{BakryEmery1985,Cheng2017}.
{Our main result is that a uniform lower bound $\kappa>0$ on the Bakry--{\'E}mery curvature gives a common decay rate $2\kappa$ for the initial contribution and each contribution from past driving in the upper bound on the MN excess EPR (Fig.~\ref{fig:intro}).}
When the force is time independent, the contribution from driving vanishes, and the upper bound decays exponentially at rate $2\kappa$.
The contribution from driving at each time equals the rate of change of the MN excess EPR due to changes in the drift alone.
By allowing arbitrary time-dependent forces, our framework can describe unconventional relaxation processes, such as those toward a state that tracks a time-dependent protocol.
Our results provide a basis for designing protocols that reduce dissipation based on the system's relaxation properties, beyond near-equilibrium conditions and slow driving.\par

{Our {derivation is} based on optimal transport theory~{\cite{Villani2003}}, in which the difference between probability distributions is quantified by the Wasserstein distance.
We focus on Wasserstein contraction, a property that the Wasserstein distance between states evolving under the same dynamics contracts exponentially~\cite{vonRenesseSturm2005,Cheng2017} {if} the Bakry--{\'E}mery curvature of the force has a uniform positive lower bound.
We combine this contraction with the geometric representation of the MN excess EPR based on optimal
transport theory~\cite{DechantSasaIto2022PRR,DechantSasaIto2022PRE} to relate the Bakry--{\'E}mery curvature to the upper bound on the excess EPR and the relaxation time scale.
In the absence of nonconservative forces, these bounds can also be derived from estimates for the relative Fisher information~\cite{BakryEmery1985,ArnoldEtAl2001,FengZuoLi2024}, as discussed in {Appendix~\ref{app:relative_fisher}}.}}\par

This paper is organized as follows. In Sec.~\ref{sec:setup}, we first introduce stochastic thermodynamics for overdamped Langevin systems and explain the excess-housekeeping decomposition of the EPR. We then review the relation between the MN decomposition and optimal transport, and the Wasserstein contraction that follows from the curvature condition.
In Sec.~\ref{sec:curvature_bound_excess}, we present our main results. We first derive an upper bound on the MN excess EPR for a fixed protocol and then extend it to time-dependent protocols.
{In Sec.~\ref{sec:examples}, we numerically illustrate our bounds using examples in the harmonic and anharmonic cases.}
In Sec.~\ref{sec:discussion}, we summarize our results and discuss their relation to previous work and directions for future research.

\section{Preliminaries}\label{sec:setup}
\subsection{Setup}

We consider an overdamped Langevin system in the $d$-dimensional Euclidean space $\mathbb{R}^d$, in contact with an equilibrium heat bath at temperature $T$ and a work source.
{The particle mobility is isotropic, and its value $\mu$ and the bath temperature $T$ are constant in space and time.
The Einstein relation gives the diffusion coefficient $D=\mu\kB T$, where $\kB$ is the Boltzmann constant.}
The work source induces a conservative force $-\bm\nabla U_t(\bm x)$ derived from the time-dependent potential $U_t(\bm x)$, and a nonconservative force $\bm f_t^{\rm nc}(\bm x)$ {acting on} the particle.
The system is generally out of equilibrium, and its probability density of position (also referred to as a state) $\rho_t(\bm x)$ at time $t$ evolves according to the Fokker--Planck equation
\begin{align}
    \partial_t\rho_t(\bm{x})&=-\bm\nabla\cdot\left[{\rho_t(\bm{x})\bm v_t(\bm{x})}\right],\label{eq:FP}\\
    \bm v_t(\bm{x})&=-\mu[\bm\nabla U_t(\bm{x})-\bm f_t^{\rm nc}(\bm{x})]-D\bm\nabla\ln\rho_t(\bm{x}).\label{eq:velocity}
\end{align}
Throughout, we assume that the probability current ${\rho_t(\bm{x})\bm v_t(\bm{x})}$ decays sufficiently fast at infinity and that boundary terms from integration by parts vanish.\par
We next formulate the entropy balance for this process and introduce the EPR as a measure of thermodynamic cost.
The entropy of the system is given by $S_t\coloneqq-\int_{\mathbb{R}^d}\rho_t(\bm x)\ln\rho_t(\bm x)\dd\bm x$~\cite{Seifert2012}.
The rate of change in the entropy of the heat bath is $-\beta\dot Q_t$, where $\dot Q_t\coloneqq\int_{\mathbb{R}^d}{\rho_t(\bm{x})\bm v_t(\bm{x})}\cdot[\bm\nabla U_t(\bm x)-\bm f_t^{\rm nc}(\bm x)]\dd\bm x$ is the rate of heat absorbed by the system and $\beta=(\kB T)^{-1}$ is the inverse temperature~\cite{Sekimoto2010}.
{The EPR is then obtained} as the rate of change in the entropy of the total system, given by the sum of these two contributions~\cite{Sekimoto2010,Seifert2012},
\begin{align}
    \dot\Sigma_t\coloneqq\dot S_t-\beta\dot Q_t.\label{eq:EP}
\end{align}
It quantifies the irreversibility of the process.\par
For a state $\rho$, we define the $\rho$-weighted inner product of vector fields $\bm u,\ \bm w$ and the induced norm by
\begin{align}
    \langle\bm u,\bm w\rangle_{\rho}
    &\coloneqq\frac1D\int_{\mathbb{R}^d}\bm u(\bm x)\cdot\bm w(\bm x)\rho(\bm x)\dd\bm x,
    \label{eq:weighted_inner_product}\\
    \|\bm u\|_\rho^2&\coloneqq\langle\bm u,\bm u\rangle_{\rho}.
    \label{eq:weighted_norm}
\end{align}
{Substituting Eqs.~\eqref{eq:FP} and \eqref{eq:velocity} into Eq.~\eqref{eq:EP} and integrating by parts, we obtain}
\begin{align}
    \dot\Sigma_t=\|\bm v_t\|_{\rho_t}^2.\label{eq:EP_norm}
\end{align}
Thus, the EPR can be viewed as the squared norm of the local mean velocity $\bm v_t(\bm x)$.
The second law of thermodynamics, $\dot\Sigma_t\geq0$, follows directly from Eq.~\eqref{eq:EP_norm}.

\begingroup
\subsection{\texorpdfstring{{Excess-housekeeping decomposition of EPR}}{Excess-housekeeping decomposition of EPR}}

We next introduce the excess-housekeeping decomposition of the EPR based on its geometric expression in Eq.~\eqref{eq:EP_norm}.
{In this paper, we adopt the formulation based on the Maes--Neto{\v{c}}n{\'y} (MN) decomposition~\cite{MaesNetocny2014}.}\par
We first introduce the variational problem needed to formulate the decomposition.
Given $\rho_t$ and $\bm v_t$, we consider the local mean velocity $\bm u$ that minimizes entropy production among those reproducing the same time evolution $\partial_t\rho_t$ as Eq.~\eqref{eq:FP}:
\begin{align}
    \bm v_t^*\coloneqq\underset{\bm u:\,\bm\nabla\cdot(\rho_t\bm u)=\bm\nabla\cdot(\rho_t\bm v_t)}
  {\operatorname{arg\,min}}\,\|\bm u\|_{\rho_t}^{2}.
    \label{eq:MN_velocity_minimization}
\end{align}
\phantomsection\label{sec:MN_weighted_poisson}The unique solution of the minimization problem in Eq.~\eqref{eq:MN_velocity_minimization} is $\bm v_t^*=\bm\nabla\phi_t^{\rm MN}$, where the potential $\phi_t^{\rm MN}$ satisfies $\bm\nabla\cdot[{\rho_t\bm v_t}]=\bm\nabla\cdot\left[{\rho_t\bm\nabla\phi_t^{\rm MN}}\right]$.\par
Here, $\bm\nabla\phi_t^{\rm MN}$ is the orthogonal projection of $\bm v_t$ onto the space of gradient fields~\cite{DechantSasaIto2022PRR} {with respect to the inner product~\eqref{eq:weighted_inner_product}}.
It follows that $\bm\nabla\phi_t^{\rm MN}$ and the remainder $\bm v_t-\bm\nabla\phi_t^{\rm MN}$ are orthogonal with respect to the $\rho_t$-weighted inner product.
Thus, the minimization problem in Eq.~\eqref{eq:MN_velocity_minimization} yields the orthogonal decomposition of the velocity $\bm v_t=\bm\nabla\phi_t^{\rm MN}+\left(\bm v_t-\bm \nabla\phi_t^{\rm MN}\right)$, where $\bm\nabla\phi_t^{\rm MN}$ and $\bm v_t-\bm\nabla\phi_t^{\rm MN}$ are called the excess velocity and the housekeeping velocity, respectively.\par
Combining this orthogonal decomposition of $\bm v_t$ with Eq.~\eqref{eq:EP_norm}, we obtain the orthogonal decomposition of the EPR,
\begin{align}
    &\dot\Sigma_t=\dot\Sigma_t^{\rm MN,ex}+\dot\Sigma_t^{\rm MN,hk},\label{eq:MN_epr_decomposition}\\
    &\dot\Sigma_t^{\rm MN,ex}\coloneqq\left\|\bm\nabla\phi_t^{\rm MN}\right\|_{\rho_t}^2,\label{eq:MN_excess_definition}\\
    &\dot\Sigma_t^{\rm MN,hk}\coloneqq\left\|\bm v_t-\bm\nabla\phi_t^{\rm MN}\right\|_{\rho_t}^2.
\end{align}
The first and second terms on the right-hand side of Eq.~\eqref{eq:MN_epr_decomposition} are called the excess EPR and the housekeeping EPR, respectively.
The excess EPR $\dot\Sigma_t^{\rm MN,ex}$ is interpreted as the minimum cost required to change the state, whereas the housekeeping EPR $\dot\Sigma_t^{\rm MN,hk}$ is interpreted as the cost associated with the velocity component that does not contribute to changes in the state.\par
\endgroup

\subsection{Optimal transport theory}
\label{sec:optimal_transport}
The MN excess EPR can be expressed in terms of the Wasserstein distance, a distance between distributions defined in optimal transport theory~\cite{DechantSasaIto2022PRR,DechantSasaIto2022PRE}.
{Using this representation, we derive upper bounds on the excess EPR from Wasserstein contraction.}
To formulate this relation, we introduce optimal transport theory.
\subsubsection{Formulation and thermodynamic interpretation}

Optimal transport provides a framework for quantifying differences between probability distributions through the minimum transport cost required to transform one distribution into the other.
It has a wide range of applications, including image analysis~\cite{RubnerTomasiGuibas2000,FerradansEtAl2014}, machine learning~\cite{CourtyEtAl2017,ArjovskyChintalaBottou2017,PeyreCuturi2019}, the analysis of diffusion equations~\cite{JordanKinderlehrerOtto1998,Otto2001}, and stochastic thermodynamics~\cite{AurellEtAl2011,NakazatoIto2021}.\par
We first formulate the optimal transport problem.
In the following, we consider probability densities with finite second moments.
To describe transport from a probability density $p$ to $q$, we consider a joint probability distribution $\pi(\dd\bm x,\dd\bm y)$ satisfying $\int_{\bm y\in\mathbb{R}^d}\pi(\dd\bm x,\dd\bm y)=p(\bm x)\dd\bm x$ and $\int_{\bm x\in\mathbb{R}^d}\pi(\dd\bm x,\dd\bm y)=q(\bm y)\dd\bm y$. Such a $\pi$ is called a transport plan from $p$ to $q$.
This probability measure $\pi(\dd\bm x,\dd\bm y)$ represents the amount of probability transported from position $\bm x$ to position $\bm y$.
Assigning the cost $|\bm x-\bm y|^2$ to transport from $\bm x$ to $\bm y$, we define the Wasserstein distance through the minimum total cost~{\cite{Villani2003}}:
\begin{align}
    {W_2(p,q)}^2
    &\coloneqq\inf_{\pi\in\Pi(p,q)}
    \int_{\mathbb{R}^d\times\mathbb{R}^d}|\bm x-\bm y|^2
    \pi(\dd\bm x,\dd\bm y).
    \label{eq:OT_W2_definition}
\end{align}
Here, $\Pi(p,q)$ is the set of all transport plans from $p$ to $q$.
For this quadratic cost, the optimal transport plan exists and is unique, since the second moments are finite and $p$ is a probability density~{\cite{Villani2003}}.

The Wasserstein distance in Eq.~\eqref{eq:OT_W2_definition} also admits a variational representation called the Benamou--Brenier formula.
Consider a density $\rho_\tau$ evolving according to the continuity equation $\partial_\tau \rho_\tau=-\bm\nabla\cdot(\rho_\tau\bm u_\tau)$ with velocity field $\bm u_\tau$ for $\tau\in[0,1]$.
Among paths satisfying the endpoint conditions $\rho_0=p$ and $\rho_1=q$, we minimize the average of the squared norm of the velocity field.
The minimum is known to equal the squared Wasserstein distance~{\cite{BenamouBrenier2000}}:
\begin{align}
    {W_2(p,q)}^2
    &=\inf_{\substack{\rho_\tau,\bm u_\tau:\,\rho_0=p,\,\rho_1=q\\
    \partial_\tau \rho_\tau=-\bm\nabla\cdot(\rho_\tau\bm u_\tau)}}
    \int_0^1\dd\tau\,{D\|\bm u_\tau\|_{\rho_\tau}^2}.
    \label{eq:OT_Benamou_Brenier}
\end{align}

{We consider the time evolution of the density $(\rho_t)_{t\in[a,b]}$ governed by Eqs.~\eqref{eq:FP} and \eqref{eq:velocity}.
Applying the Benamou--Brenier formula in Eq.~\eqref{eq:OT_Benamou_Brenier} to $p=\rho_t$ and $q=\rho_{t+\epsilon}$,
we obtain~\cite{AmbrosioGigliSavare2008}}
\begin{align}
    \lim_{\epsilon\to0^+}
    \frac{{W_2(\rho_{t+\epsilon},\rho_t)}^2}{\epsilon^2}
    =\inf_{\bm u:\,\partial_t \rho_t=-\bm\nabla\cdot(\rho_t\bm u)}
    {D\|\bm u\|_{\rho_t}^2}.
    \label{eq:OT_metric_speed}
\end{align}
{Here, the minimization is taken over velocity fields $\bm u$ at time $t$ for fixed $\rho_t$ and $\partial_t\rho_t$.}
Thus, optimal transport between $\rho_t$ and $\rho_{t+\epsilon}$ for an infinitesimal $\epsilon$ can be formulated as the minimization of the cost under the constraint in Eq.~\eqref{eq:OT_metric_speed}, which has the form of the Fokker--Planck equation~\eqref{eq:FP}.
The minimum is known to be attained by a gradient field satisfying $\bm\nabla\cdot(\rho_t\bm v_t)=\bm\nabla\cdot(\rho_t\bm\nabla\phi_t^{\rm MN})$.

\begingroup
The correspondence between the minimization problem defining the excess velocity and {the variational representation in Eq.~\eqref{eq:OT_metric_speed}} yields an expression for the MN excess EPR in terms of the Wasserstein distance.
The minimum on the right-hand side of Eq.~\eqref{eq:OT_metric_speed}, divided by $D$, equals the minimum of the variational problem for the MN decomposition in Eq.~\eqref{eq:MN_velocity_minimization}.
Thus, for the density evolution, we have~{\cite{DechantSasaIto2022PRR}}
\begin{align}
    \dot\Sigma_t^{\rm MN,ex}
    &={\|\bm\nabla\phi_t^{\rm MN}\|_{\rho_t}^2}
    \\
    &=\lim_{\epsilon\to0^+}
    \frac{{W_2(\rho_{t+\epsilon},\rho_t)}^2}{D\epsilon^2}
    \label{eq:MN_metric_speed_preliminary}
\end{align}
Equation~\eqref{eq:MN_metric_speed_preliminary} allows us to study the time evolution of the MN excess EPR in terms of how the Wasserstein distance changes with time.\par
\endgroup

\subsubsection{Bakry--{\'E}mery curvature and Wasserstein contraction}
We introduce Wasserstein contraction, which provides an important bound on the time evolution of the Wasserstein distance.
Wasserstein contraction is the property that the Wasserstein distance between two distributions evolving under the same protocol decreases with time~\cite{vonRenesseSturm2005,NatilePeletierSavare2011,FerreiraValenciaGuevara2018}.
It is used to analyze the stability and convergence of dynamics, with applications to stability and error bounds in machine learning~\cite{BellemareDabneyMunos2017,DabneyEtAl2018,FarghlyRebeschini2021,HuhRebeschini2024}, the relation between spatial curvature and diffusion~\cite{vonRenesseSturm2005,Kuwada2010}, and relaxation of nonlinear diffusion~\cite{CarrilloMcCannVillani2003,CarrilloMcCannVillani2006}.\par
\begingroup
To specify the conditions for Wasserstein contraction, we first define several quantities.
We write the drift as
\begin{align}
    \bm b_t\coloneqq\mu[-\bm\nabla U_t+\bm f_t^{\rm nc}].
    \label{eq:physical_drift}
\end{align}
\endgroup
The Fokker--Planck generator $\mathcal L_t^*$ acting on densities $q$ and the generator $\mathcal L_t$ acting on observables $f$ are defined by
\begin{align}
    \mathcal L_t^*q&\coloneqq D\Delta q-\bm\nabla\cdot({q\bm b_t}),
    \label{eq:physical_forward_generator}\\
    \mathcal L_tf&\coloneqq D\Delta f+\bm b_t\cdot\bm\nabla f
    \label{eq:physical_backward_generator}
\end{align}
respectively.
These operators are adjoint to each other.
We also define the linear operator $\mathcal P_{t,0}$ describing the time evolution from time $0$ to $t$ by
\begin{align}
    \partial_t(\mathcal P_{t,0}q)&=\mathcal L_t^*(\mathcal P_{t,0}q),
    \label{eq:physical_propagator}\\
    \mathcal P_{0,0}q&=q.
    \label{eq:physical_propagator_initial}
\end{align}
The density at time $t$ can be written as $\rho_t=\mathcal P_{t,0}\rho_0$, where $\rho_0$ is the initial density.
Similarly, $\mathcal P_{t,s}$ denotes the time evolution from $s$ to $t$.
If we shift the time origin to an arbitrary time $r$, the new $t$ and $s$ denote the times elapsed since $r$.
The quantities $\bm b_t$ and $\mathcal P_{t,s}$ after the shift correspond, respectively, to $\bm b_{r+t}$ and $\mathcal P_{r+t,r+s}$ before the shift.\par

\begingroup
We next introduce the curvature which plays an important role in specifying the conditions for Wasserstein contraction.
For the generator $\mathcal L_t$, we define the Bakry--{\'E}mery curvature $\mathsf K_t$ to be the symmetric matrix satisfying the Bochner-type identity
\begin{align}
    &\frac12\mathcal L_t|\bm\nabla f|^2
    -\bm\nabla f\cdot\bm\nabla(\mathcal L_t f)\notag\\
    &\qquad=D\sum_{i,j}(\partial_i\partial_j f)^2
    +(\bm\nabla f)^{\mathsf T}\mathsf K_t\bm\nabla f
    \label{eq:BE_generator_identity}
\end{align}
for every smooth scalar function $f$~\cite{BakryEmery1985,BakryGentilLedoux2014}.
Substituting Eq.~\eqref{eq:physical_backward_generator} into the left-hand side of Eq.~\eqref{eq:BE_generator_identity}, we obtain
\begin{align}
    &\frac12\mathcal L_t|\bm\nabla f|^2
    -\bm\nabla f\cdot\bm\nabla(\mathcal L_t f)\notag\\
    &\qquad=D\sum_{i,j}(\partial_i\partial_j f)^2\notag\\
    &\qquad\quad-\sum_{i,j}(\partial_i f)(\partial_i b_{t,j})(\partial_j f).
    \label{eq:BE_generator_euclidean}
\end{align}
Comparing the second terms on the right-hand sides of Eqs.~\eqref{eq:BE_generator_identity} and \eqref{eq:BE_generator_euclidean} and using the definition of the drift in Eq.~\eqref{eq:physical_drift}, we obtain
\begin{align}
    \mathsf K_t(\bm x)
    &=-\operatorname{sym}(\bm\nabla\bm b_t)(\bm x)
    \\
    &=\mu\operatorname{Hess}U_t(\bm x)
    -\mu\operatorname{sym}(\bm\nabla\bm f_t^{\rm nc})(\bm x).
    \label{eq:BE_curvature_tensor}
\end{align}
Here, we denote by \((\boldsymbol{\nabla}\boldsymbol b_t)_{ij}=\partial_i b_{t,j}\) the Jacobian of the drift, by \(\operatorname{sym}(M)=(M+M^{\mathsf T})/2\) the symmetric part of a matrix \(M\), and by \((\operatorname{Hess}f)_{ij}=\partial_i\partial_j f\) the Hessian of a scalar function \(f\). 
\endgroup
Note that, in settings with a general Riemannian manifold, the curvature \(\mathsf K_t\) includes contributions from Ricci curvature and the drift, whereas in the flat space considered here, only spatial variation in the drift contributes.
Physically, the component of $\mathsf K_t$ in each direction represents the rate at which the drift reduces the distance between two nearby particles.
Thus, if the Bakry--{\'E}mery curvature is bounded below by a positive constant, the drift acts to bring nearby particles closer together.
When only conservative forces are present, $\mathsf K_t=\mu \operatorname{Hess}U_t$, which is the Hessian of the potential multiplied by the mobility.
\par
With the above preliminaries, we now discuss Wasserstein contraction. 
In mathematics, Wasserstein contraction has mainly been studied on Riemannian manifolds, but since this study deals with systems in Euclidean space, we restrict ourselves to the case of Euclidean space. Wasserstein contraction in this case can be summarized in the following proposition. In what follows, $I_d$ denotes the $d$-dimensional identity matrix, and $A\geq B$ means that $A-B$ is positive semidefinite.

\begin{proposition}%
\label{prop:Wasserstein_contraction}
Let $\kappa\in\mathbb R$. The curvature condition
\begin{align}
    \mathsf K_t(\bm x)\geq\kappa I_d
    \label{eq:curvature_condition_excess}
\end{align}
for all $\bm x\in\mathbb R^d$ and $t\geq0$ is equivalent to the inequality
\begin{align}
    W_2(\mathcal P_{t,s}p,\mathcal P_{t,s}q)
    \leq e^{-\kappa(t-s)}W_2(p,q)
    \label{eq:OT_contraction}
\end{align}
for any two probability densities $p$ and $q$ and all ${0\leq s\leq t}$~{\cite{Cheng2017}}.
\end{proposition}
In particular, if the Bakry--{\'E}mery curvature is uniformly bounded below by \(\kappa>0\), the Wasserstein distance decays exponentially with a rate of at least \(\kappa\). For evolution with a time-independent gradient drift, this Wasserstein contraction was originally understood by considering gradient flows with respect to the Wasserstein distance from optimal transport~\cite{Otto2001,CarrilloMcCannVillani2003,CarrilloMcCannVillani2006}. More recently, it has also been applied to evolution with non-gradient drifts~{\cite{NatilePeletierSavare2011}}
and time-dependent drifts~\cite{ArnaudonCoulibalyThalmaier2011,Cheng2017}.
We remark that Eq.~\eqref{eq:OT_contraction} requires the two distributions to evolve under the same protocol.

\section{Main results}
\label{sec:curvature_bound_excess}

\begin{figure*}[t]
    \centering
    \includegraphics[width=\textwidth]{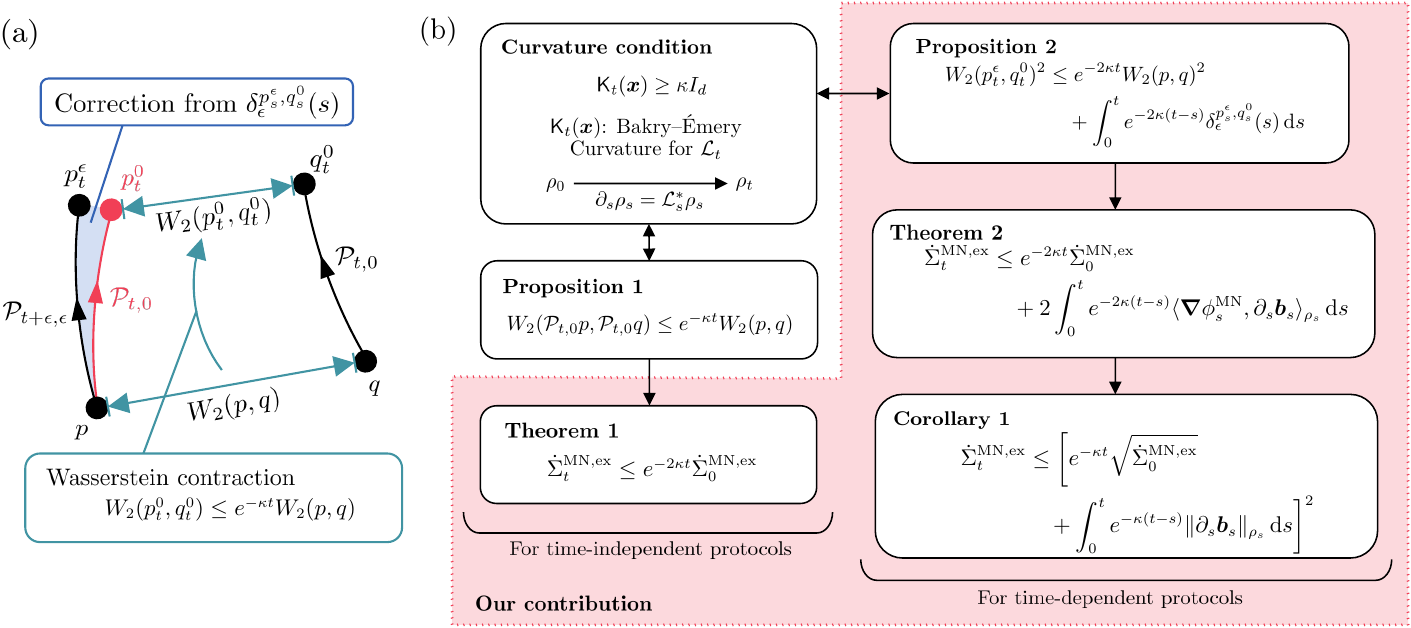}
    \caption{
        (a) Schematic of the time shift in Wasserstein contraction (Proposition~\ref{prop:MN_time_shift}).
        (b) Logical structure of the derivation of the upper bounds. The regions shaded in red indicate the contributions of this work.
    }
    \label{fig:outline_MN}
\end{figure*}

With the above preliminaries, we present bounds on the MN excess EPR in terms of a curvature lower bound.
The logical structure of this section is summarized in Fig.~\ref{fig:outline_MN}(b).
We first present the result for the simplest case of a time-independent protocol. This result follows directly from the Wasserstein contraction.
We then consider time-dependent protocols. Since Wasserstein contraction cannot be applied directly in this case, we introduce a time shift into the contraction.
We use this time shift to determine the common decay rate of the weights of the initial contribution and the contributions from past driving in the upper bound.

\subsection{Time-independent protocols}
\label{subsec:MN_autonomous}
First, we consider a time-independent protocol, i.e., $\bm b_t=\bm b_0$.
In this case, an upper bound on the MN excess EPR follows immediately from Wasserstein contraction~\eqref{eq:OT_contraction}, as summarized in the following theorem.

\begin{theorem}%
\label{thm:MN_autonomous}
Under a time-independent drift $\bm b_t=\bm b_0$, consider a state $\rho_t$ evolving according to Eqs.~\eqref{eq:FP} and \eqref{eq:velocity}.
If the Bakry--\'{E}mery curvature $\mathsf K_t$ of $\mathcal{L}_t$ has a uniform lower bound {$\kappa\in\mathbb R$}, i.e., Eq.~\eqref{eq:curvature_condition_excess} holds, then, for any $t\geq0$,
\begin{align}
    \dot\Sigma_t^{\rm MN,ex}
    &\leq e^{-2\kappa t}\dot\Sigma_0^{\rm MN,ex}.
    \label{eq:MN_autonomous_integrated}
\end{align}
For $t>0$, equality holds in Eq.~\eqref{eq:MN_autonomous_integrated} if and only if %
\begin{align}
    \operatorname{Hess}\phi_s^{\rm MN}&=0,
    \label{eq:MN_autonomous_equality_hessian}\\
    \mathsf K_s\bm\nabla\phi_s^{\rm MN}
    &=\kappa\bm\nabla\phi_s^{\rm MN}
    \label{eq:MN_autonomous_equality_conditions}
\end{align}
hold for all times $s$ in the interval $[0,t]$.
\end{theorem}

Before presenting the proof, we explain the physical meaning of this result. Equation~\eqref{eq:MN_autonomous_integrated} shows that, for a fixed protocol, a uniform positive lower bound $\kappa$ on the Bakry--{\'E}mery curvature associated with the time evolution of the system gives an exponentially decaying upper bound on the MN excess EPR, with decay rate $2\kappa$.
This bound holds even when the housekeeping EPR remains positive in the steady state.
The first equality condition, Eq.~\eqref{eq:MN_autonomous_equality_hessian}, means that the excess velocity governing the evolution of the state is spatially uniform.
The second condition, Eq.~\eqref{eq:MN_autonomous_equality_conditions}, means that the curvature in the direction of the excess velocity equals the lower bound $\kappa$.
For example, consider relaxation in a one-dimensional harmonic potential $U(x)=\kappa x^2/(2\mu)$ from a Gaussian state obtained by translating the equilibrium state. The variance remains $D/\kappa$, while only the mean position returns to the trap center.
In this case, both conditions hold at all times, and the excess EPR decays at the rate $2\kappa$.
\par

We derive {Theorem~\ref{thm:MN_autonomous}} from Wasserstein contraction~\eqref{eq:OT_contraction}.
We first bound the Wasserstein distance $W_2(\rho_{t+\epsilon},\rho_t)$ appearing in Eq.~\eqref{eq:MN_metric_speed_preliminary} for the MN excess EPR.
Since the protocol is time independent, $\mathcal{P}_{t+\epsilon,\epsilon}=\mathcal{P}_{t,0}$.
We can therefore write $\rho_{t+\epsilon}=\mathcal{P}_{t,0}\rho_\epsilon$ and $\rho_t=\mathcal{P}_{t,0}\rho_0$.
Hence we obtain
\begin{align}
    W_2(\rho_{t+\epsilon},\rho_t)
    &=W_2(\mathcal{P}_{t,0}\rho_\epsilon,\mathcal{P}_{t,0}\rho_0),
\end{align}
which is the Wasserstein distance between the densities obtained by applying the same evolution operator $\mathcal{P}_{t,0}$ to the probability densities $\rho_\epsilon$ and $\rho_0$.
We can therefore apply Wasserstein contraction~\eqref{eq:OT_contraction} directly to obtain, for any time difference $\epsilon>0$,
\begin{align}
    {W_2(\rho_{t+\epsilon},\rho_t)}^2
    &\leq e^{-2\kappa t}{W_2(\rho_\epsilon,\rho_0)}^2.
    \label{eq:MN_autonomous_transport}
\end{align}
We divide both sides of Eq.~\eqref{eq:MN_autonomous_transport} by $D\epsilon^2$.
By Eq.~\eqref{eq:MN_metric_speed_preliminary}, as $\epsilon\to0^+$, the left-hand side converges to $\dot\Sigma_t^{\rm MN,ex}$ and the right-hand side to $e^{-2\kappa t}\dot\Sigma_0^{\rm MN,ex}$.
This yields Eq.~\eqref{eq:MN_autonomous_integrated}.
The equality conditions are proved in Appendix~\ref{app:MN_direct_proof}.

\subsection{Time shift in Wasserstein contraction}
\label{subsubsec:MN_Wasserstein_time_shift}

Next, we consider a time-dependent drift $\bm b_t$.
We first explain why Wasserstein contraction cannot be applied directly in this case.
The Wasserstein distance on the right-hand side of Eq.~\eqref{eq:MN_metric_speed_preliminary} can be written as $W_2(\rho_{t+\epsilon},\rho_t)
=W_2(\mathcal{P}_{t+\epsilon,\epsilon}\rho_\epsilon,\mathcal{P}_{t,0}\rho_0)$.
For a time-dependent protocol, in contrast to the static case, $\mathcal{P}_{t+\epsilon,\epsilon}\neq\mathcal{P}_{t,0}$, so the arguments of the Wasserstein distance are obtained by {applying} different {evolution operators} to $\rho_\epsilon$ and $\rho_0$, respectively.
Thus, the usual Wasserstein contraction cannot be applied to this distance.\par

To address this case, we consider Wasserstein contraction for the time evolutions shifted in time.
We refer to this evaluation as a time shift in {Wasserstein contraction}, which is formulated in the following proposition.\par
\begin{proposition}%
\label{prop:MN_time_shift}
Consider the time evolution defined by Eqs.~\eqref{eq:physical_propagator} and \eqref{eq:physical_propagator_initial}, and let $\mathsf K_t$ denote the Bakry--{\'E}mery curvature of the generator $\mathcal L_t$.
For initial densities $p$ and $q$ at times $\epsilon\geq0$ and $0$, respectively, we write $p_s^\epsilon\coloneqq\mathcal P_{s+\epsilon,\epsilon}p$ and $q_s^0\coloneqq\mathcal P_{s,0}q$.

\begin{samepage}
Let $\kappa\in\mathbb R$. The curvature condition~\eqref{eq:curvature_condition_excess} 
is equivalent to the inequality
\begin{align}
    {W_2(p_t^\epsilon,q_t^0)}^2
    \leq{}&e^{-2\kappa t}{W_2(p,q)}^2\notag\\
    &+\int_0^t e^{-2\kappa(t-s)}
    \delta_\epsilon^{p_s^\epsilon,q_s^0}(s)\dd s
    \label{eq:MN_arbitrary_shift_integrated}
\end{align}
for any choice of the time origin and any two initial densities $p$ and $q$.
\end{samepage}
{We define}
\begin{align}
    \delta_\epsilon^{p,q}(s)
    \coloneqq{}&2\int(\bm x-\bm y)\notag\\*
    &\quad{\cdot}[\bm b_{s+\epsilon}(\bm x)-\bm b_s(\bm x)]
    \dd\pi^{p,q},
    \label{eq:MN_arbitrary_shift_source}
\end{align}
for any densities $p$ and $q$, where $\pi^{p,q}$ is an optimal transport plan from $p(\bm x)$ to $q(\bm y)$.
\end{proposition}

{In Proposition~\ref{prop:MN_time_shift}, the first and second terms on the right-hand side of Eq.~\eqref{eq:MN_arbitrary_shift_integrated} give the initial contribution and the contributions from past driving, respectively. 
At time $s$, the correction $\delta_\epsilon^{p_s^\epsilon,q_s^0}(s)$ in Eq.~\eqref{eq:MN_arbitrary_shift_source} compares the drifts at time $s+\epsilon$ and $s$, reflecting the time-dependence of the drift. 
For $\kappa>0$, the initial contribution and the contributions from past driving are weighted by exponential factors that decay at rate $2\kappa$.}
This behavior is shown schematically in Fig.~\ref{fig:outline_MN}(a).
For a time-independent protocol, this correction vanishes, and the usual Wasserstein contraction is recovered. 
{The proof of this proposition is given in Appendix~\ref{app:MN_time_shift_proof}.}

\subsection{Time-dependent protocols}
\label{subsec:MN_nonautonomous}

We now use the time shift in Wasserstein contraction to bound the MN excess EPR under time-dependent protocols.
We first state this bound as a theorem and then prove it.
Next, as a corollary of this theorem, we consider an upper bound expressed solely in terms of sample averages of known quantities.
We next give the expressions for time-independent nonconservative forces.
We then explain a relaxation phenomenon characterized by this bound, namely, relaxation toward a state that follows a time-dependent protocol.
This is an unconventional relaxation phenomenon that can be described by allowing the time dependence of the protocol.
Finally, we comment on a bound for the Hatano--Sasa (HS) decomposition.

\subsubsection{Upper bound on the MN excess EPR and relaxation time scale}
\label{subsubsec:MN_main_inequality}

By exploiting the time shift in the Wasserstein contraction, the MN excess EPR can be bounded in terms of the initial contribution and the contributions from past driving.
Our result is summarized as the following theorem.

\begin{theorem}%
\label{thm:MN_driven}
Let $\rho_t$ be a state evolving according to Eqs.~\eqref{eq:FP} and \eqref{eq:velocity}.
Suppose that the Bakry--\'{E}mery curvature $\mathsf K_t$ of $\mathcal{L}_t$ satisfies Eq.~\eqref{eq:curvature_condition_excess} for some $\kappa\in\mathbb R$.
Then, for all $t\geq0$,
\begin{align}
    \dot\Sigma_t^{\rm MN,ex}
    \leq{}&e^{-2\kappa t}\dot\Sigma_0^{\rm MN,ex}
    \notag\\
    &+2\int_0^t e^{-2\kappa(t-s)}
    \left\langle\bm\nabla\phi_s^{\rm MN},
    \partial_s\bm b_s\right\rangle_{\rho_s}\dd s.
    \label{eq:MN_driven_integrated}
\end{align}
For $t>0$, equality holds in Eq.~\eqref{eq:MN_driven_integrated} if and only if %
\begin{align}
    \operatorname{Hess}\phi_s^{\rm MN}&=0\quad\text{and}
    \label{eq:MN_driven_equality_hessian}\\*
    \mathsf K_s\bm\nabla\phi_s^{\rm MN}
    &=\kappa\bm\nabla\phi_s^{\rm MN}\quad\text{for all }s\in[0,t].
    \label{eq:MN_driven_equality_conditions}
\end{align}
\end{theorem}

The physical meaning of Theorem~\ref{thm:MN_driven} is as follows. In the upper bound~\eqref{eq:MN_driven_integrated}, the initial contribution and the contributions from past driving are weighted by exponential factors that decay at rate $2\kappa$ for a curvature lower bound $\kappa>0$.
Thus, even for a time-dependent protocol, the relaxation time scale in the upper bound on the MN excess EPR is governed by the Bakry--{\'E}mery curvature.\par
Next, we consider the meaning of $2\langle\bm\nabla\phi_s^{\rm MN},\partial_s\bm b_s\rangle_{\rho_s}$ in the correction term on the right-hand side of Eq.~\eqref{eq:MN_driven_integrated}.
Let $P_\rho$ denote the operator of orthogonal projection of vector fields onto the space of gradient fields with respect to the {$\rho$-weighted inner product} $\langle\cdot,\cdot\rangle_{\rho}$. Given a state $\rho$ and a drift field $\bm b$, the MN excess potential $\phi^{\rm MN}[\rho,\bm b]$ for the corresponding velocity $\bm v=\bm b-D\bm \nabla\ln \rho$ is determined by
\begin{align}
    \bm\nabla\phi^{\rm MN}[\rho,\bm b]
    &=P_\rho\bigl(\bm b-D\bm\nabla\ln \rho\bigr).
    \label{eq:MN_potential_functional}
\end{align}
The corresponding MN excess EPR is denoted by $\dot\Sigma^{\rm MN,ex}[\rho,\bm b]\coloneqq\|\bm\nabla\phi^{\rm MN}[\rho,\bm b]\|_\rho^2$.
For a functional $F$ of the state and the drift field, we define the differential operator $\partial_t^{(\bm{b}_t)}$ as
\begingroup
\begin{align}
    \partial_t^{(\bm b_t)}F[\rho_t,\bm b_t]
    &=\int_{\mathbb R^d}
    \frac{\delta F}{\delta\bm b(\bm x)}[\rho_t,\bm b_t]\cdot\partial_t\bm b_t(\bm x)\dd\bm x,
    \label{eq:fixed_density_functional_derivative}
\end{align}
where $\delta F/\delta\bm b(\bm x)$ is the functional derivative with respect to the drift field.
This corresponds to the directional derivative along the change in the drift $\partial_t\bm b_t$ {with $\rho_t$ held fixed}.
\endgroup
Since $P_{\rho_t}$ is also held fixed in this derivative, Eq.~\eqref{eq:MN_potential_functional} gives $\partial_t^{(\bm b_t)}\bm{\nabla}\phi^{\rm MN}=P_{\rho_t}\partial_t\bm b_t$. Because $\bm\nabla\phi_t^{\rm MN}$ is a gradient field, the orthogonal projection can be omitted from the inner product with this field, yielding
\begin{align}
    \partial_t^{(\bm b_t)}\dot\Sigma^{\rm MN,ex}[\rho_t,\bm b_t]
    &=2\left\langle\bm\nabla\phi_t^{\rm MN},\partial_t\bm b_t\right\rangle_{\rho_t}.
    \label{eq:MN_fixed_density_driving_rate}
\end{align}
The second term in Eq.~\eqref{eq:MN_driven_integrated} is the integral of this rate of change weighted by the exponential factor.
Thus, the contribution from driving at time $t$ on the right-hand side of Eq.~\eqref{eq:MN_fixed_density_driving_rate} equals the directional derivative of the MN excess EPR along the change in the drift $\partial_t\bm b_t$ {with $\rho_t$ held fixed}.
When the drift field is time independent, this term vanishes, and the upper bound in the previous subsection is recovered.\par

The equality conditions are the same as in the time-independent case, requiring that the excess velocity is spatially uniform, and the curvature in the direction of the excess velocity is $\kappa$.

{Theorem~\ref{thm:MN_driven} can be derived from the time shift in Wasserstein contraction (Proposition~\ref{prop:MN_time_shift}). Substituting $p=\rho_\epsilon$ and $q=\rho_0$ into Proposition~\ref{prop:MN_time_shift}, we obtain $p_s^\epsilon=\rho_{s+\epsilon}$ and $q_s^0=\rho_s$.}
Thus, Eq.~\eqref{eq:MN_arbitrary_shift_integrated} immediately gives
\begin{align}
    {W_2(\rho_{t+\epsilon},\rho_t)}^2
    \leq{}&e^{-2\kappa t}{W_2(\rho_\epsilon,\rho_0)}^2
    \notag\\
    &+\int_0^t e^{-2\kappa(t-s)}
    \delta_\epsilon^{\rho_{s+\epsilon},\rho_s}(s)\dd s.
    \label{eq:MN_finite_shift_integrated}
\end{align}
It remains to evaluate the limit $\epsilon\to0^+$ of the correction $\delta_\epsilon^{\rho_{s+\epsilon},\rho_s}(s)$ in Eq.~\eqref{eq:MN_finite_shift_integrated} divided by $D\epsilon^2$.

{
In the optimal transport plan $\pi^{\rho_{s+\epsilon},\rho_s}$, $\bm x$ and $\bm y$ correspond to the densities at times $s+\epsilon$ and $s$, respectively.
Applying the first-order expansion in optimal transport~{\cite{AmbrosioGigliSavare2008}}, we obtain the following relation when taking averages with respect to $\pi^{\rho_{s+\epsilon},\rho_s}$:
\begin{align}
    \bm x-\bm y
    =\epsilon\bm\nabla\phi_s^{\rm MN}(\bm x)+o(\epsilon).
\end{align}
On the other hand, the leading term of the drift difference $[\bm b_{s+\epsilon}(\bm x)-\bm b_s(\bm x)]/\epsilon$ is the time derivative $\partial_s\bm b_s(\bm x)$ of the drift.
The marginal density of $\bm x$ under this plan is $\rho_{s+\epsilon}$, which converges to $\rho_s$ as $\epsilon\to0^+$.
Thus, Eq.~\eqref{eq:MN_arbitrary_shift_source} gives
\begin{align}
    \lim_{\epsilon\to0^+}
    \frac{\delta_\epsilon^{\rho_{s+\epsilon},\rho_s}(s)}{D\epsilon^2}
    &=\frac{2}{D}\int_{\mathbb{R}^d}\rho_s
    \bm\nabla\phi_s^{\rm MN}\cdot\partial_s\bm b_s\dd\bm x
    \\
    &=2\left\langle\bm\nabla\phi_s^{\rm MN},
    \partial_s\bm b_s\right\rangle_{\rho_s}.
    \label{eq:MN_time_shift_source_limit}
\end{align}
}
Dividing Eq.~\eqref{eq:MN_finite_shift_integrated} by $D\epsilon^2$, exchanging the limit in Eq.~\eqref{eq:MN_time_shift_source_limit} and the time integral, and using the expression for the MN excess EPR in Eq.~\eqref{eq:MN_metric_speed_preliminary}, we obtain inequality~\eqref{eq:MN_driven_integrated}.

Note that Theorems~\ref{thm:MN_autonomous} and~\ref{thm:MN_driven} can also be proved by directly calculating and bounding the time derivative of the MN excess EPR. Appendix~\ref{app:MN_direct_proof} gives this alternative proof and the equality conditions for both theorems.

\subsubsection{Upper bound in terms of the magnitude of driving}
\label{subsubsec:MN_protocol_bounds}

Although the upper bound in Theorem~\ref{thm:MN_driven} is tight and can be saturated, evaluating it generally requires the excess velocity.
Here, as a corollary of Theorem~\ref{thm:MN_driven}, we obtain an upper bound that can be used without calculating the excess velocity.

\begin{corollary}
\label{cor:MN_protocol_bound}
Consider a state $\rho_t$ evolving according to Eqs.~\eqref{eq:FP} and \eqref{eq:velocity}.
If the Bakry--\'{E}mery curvature $\mathsf K_t$ of $\mathcal{L}_t$ has a uniform lower bound {$\kappa\in\mathbb R$}, i.e., Eq.~\eqref{eq:curvature_condition_excess} holds, then, for any $t\geq0$,
\begin{align}
    \dot\Sigma_t^{\rm MN,ex}
    \leq{}&\biggl[e^{-\kappa t}
    \sqrt{\dot\Sigma_0^{\rm MN,ex}}
    \notag\\
    &\quad+\int_0^t e^{-\kappa(t-s)}
    \|\partial_s\bm b_s\|_{\rho_s}\dd s
    \biggr]^2.
    \label{eq:MN_protocol_bound}
\end{align}
\end{corollary}

We prove this corollary using the differential form of Theorem~\ref{thm:MN_driven} [Eq.~{\eqref{eq:app_MN_direct_integrating_factor}}], expressed as
\begin{align}
    \frac{\dd}{\dd s}\dot\Sigma_s^{\rm MN,ex}
    \leq-2\kappa\dot\Sigma_s^{\rm MN,ex}
    +2\left\langle\bm\nabla\phi_s^{\rm MN},
    \partial_s\bm b_s\right\rangle_{\rho_s},
    \label{eq:MN_driven_differential}
\end{align}
and the Cauchy--Schwarz inequality
\begin{align}
    \left\langle\bm\nabla\phi_s^{\rm MN},
    \partial_s\bm b_s\right\rangle_{\rho_s}
    &\leq\sqrt{\dot\Sigma_s^{\rm MN,ex}}\,
    \|\partial_s\bm b_s\|_{\rho_s}.
    \label{eq:MN_protocol_source_bound}
\end{align}
Substituting Eq.~\eqref{eq:MN_protocol_source_bound} into Eq.~\eqref{eq:MN_driven_differential}, dividing by $\sqrt{\dot\Sigma_s^{\rm MN,ex}}$, and integrating yields this corollary.\par

We now compare the upper bounds in Theorem~\ref{thm:MN_driven} and Corollary~\ref{cor:MN_protocol_bound}.
For $\kappa>0$, the weights of the initial contribution and the contributions from past driving decay at the same rate $2\kappa$ in Eqs.~\eqref{eq:MN_driven_integrated} and~\eqref{eq:MN_protocol_bound}.
Expanding the square in Eq.~\eqref{eq:MN_protocol_bound}, we see that even the cross terms contain two exponential factors, each decaying at rate $\kappa$.
The integral in Eq.~\eqref{eq:MN_protocol_bound} depends on $\partial_s\bm b_s$ only through its norm $\|\partial_s\bm b_s\|_{\rho_s}$.
Thus, information about the direction of $\partial_s\bm b_s$ relative to the excess velocity $\bm\nabla\phi_s^{\rm MN}$ is lost in Corollary~\ref{cor:MN_protocol_bound}.
On the other hand, if the time derivative of the drift is known, the correction term in Corollary~\ref{cor:MN_protocol_bound} can be evaluated from sample averages computed from position data, without estimating the excess velocity.
Note that if the nonconservative force is time-independent, the correction in Theorem~\ref{thm:MN_driven} can also be evaluated from sample averages of known functions without estimating the excess velocity, which we discuss in Section~\ref{subsubsec:MN_conservative}.\par

Equality in Eq.~\eqref{eq:MN_protocol_bound} is achieved when the equality conditions~\eqref{eq:MN_driven_equality_hessian} and~\eqref{eq:MN_driven_equality_conditions} of Theorem~\ref{thm:MN_driven} hold and the Cauchy--Schwarz inequality~\eqref{eq:MN_protocol_source_bound} is saturated.
The latter condition can be written as
\begin{align}
    \partial_s\bm b_s(\bm x)
    &=\alpha_s\bm\nabla\phi_s^{\rm MN}(\bm x),\quad 0<s\leq t,
    \label{eq:MN_protocol_equality_alignment}
\end{align}
where $\alpha_s\geq0$ is independent of position.
{This means that the time derivative of the drift is proportional to the excess velocity, with a nonnegative coefficient that is independent of position.}\par

\subsubsection{{Time-independent nonconservative force}}
\label{subsubsec:MN_conservative}

{
As a special case of Theorem~\ref{thm:MN_driven}, we consider a time-independent nonconservative force.
Since $\partial_s\bm b_s=-\mu\bm\nabla\partial_s U_s$ is a gradient field, using the orthogonality of the MN decomposition and integrating by parts, we obtain
\begin{align}
    &\langle\bm\nabla\phi_s^{\rm MN},\partial_s\bm b_s\rangle_{\rho_s}\notag\\
    &\quad=\langle\bm v_s,\partial_s\bm b_s\rangle_{\rho_s}
    \label{eq:static_nc_driving_projection}\\
    &\quad=\int_{\mathbb R^d}\rho_s
    \left[\bm\nabla\cdot\partial_s\bm b_s
    +\frac{\bm b_s\cdot\partial_s\bm b_s}{D}\right]\dd\bm x.
    \label{eq:static_nc_driving_average}
\end{align}
Thus, given \(\boldsymbol b_s\) and \(\partial_s\boldsymbol b_s\), we can evaluate the correction in Theorem \ref{thm:MN_driven} from the average in Eq.~\eqref{eq:static_nc_driving_average} at each time \(s\), without estimating the excess velocity.
}

{{In particular,}} in the absence of nonconservative forces, Theorem~\ref{thm:MN_driven} provides an upper bound on the total EPR, and its correction is expressed solely in terms of averages of quantities that can be calculated from the potential.
When $\bm f_t^{\rm nc}=\bm0$, the local mean velocity is $\bm v_t=-\mu\bm\nabla U_t-D\bm\nabla\ln\rho_t$, which is itself a gradient field.
Thus, the projection onto gradient fields in the MN decomposition leaves this velocity unchanged, giving $\bm\nabla\phi_t^{\rm MN}=\bm v_t$ and $\dot\Sigma_t^{\rm MN,hk}=0$.
In other words, the excess EPR coincides with the total EPR, $\dot\Sigma_t^{\rm MN,ex}=\dot\Sigma_t$.

In this case, the curvature is $\mathsf K_t=\mu\operatorname{Hess}U_t$.
If the curvature condition $\mu\operatorname{Hess}U_t\geq\kappa I_d$ holds, Theorem~\ref{thm:MN_driven} can be written as
\begin{align}
    \dot\Sigma_t
    \leq{}&e^{-2\kappa t}\dot\Sigma_0\notag\\
    &+2\int_0^t e^{-2\kappa(t-s)}
    \langle\bm v_s,\partial_s\bm b_s\rangle_{\rho_s}\dd s.
    \label{eq:conservative_driven_bound}
\end{align}
Substituting $\bm b_s=-\mu\bm\nabla U_s$ into Eq.~\eqref{eq:static_nc_driving_average},
we obtain
{
\begin{align}
    &\langle\bm v_s,\partial_s\bm b_s\rangle_{\rho_s}\notag\\
    &\quad=\mu\int_{\mathbb{R}^d}\rho_s
    \left[\beta\bm\nabla U_s\cdot\bm\nabla\partial_s U_s
    -\Delta\partial_s U_s\right]\dd\bm x.
    \label{eq:conservative_driving_average}
\end{align}
}Given $U_s$, we can evaluate the bound in Eq.~\eqref{eq:conservative_driven_bound} from the initial EPR and the average in Eq.~\eqref{eq:conservative_driving_average} at each time $s$.
For $\partial_s U_s=0$ and $\kappa>0$, Eq.~\eqref{eq:conservative_driven_bound} reduces to the exponential decay for the total EPR.

{In the absence} of nonconservative forces, the EPR equals the relative Fisher information with respect to the instantaneous equilibrium state~\cite{VanDenBroeckEsposito2010FP}.
Thus, Eq.~\eqref{eq:conservative_driven_bound} and its time-independent special case can also be derived from the estimates for the relative Fisher information~\cite{FengZuoLi2024,ArnoldEtAl2001} [see Appendix~\ref{app:relative_fisher}].
In the presence of nonconservative forces, however, the MN excess EPR cannot in general be written as a relative Fisher information with respect to a reference density independent of $\rho_t$, so these estimates cannot be applied directly.

\subsubsection{Dissipation in tracking states}
\label{subsubsec:MN_periodic_state}

Theorem~\ref{thm:MN_driven} also allows us to evaluate dissipation during an unconventional relaxation process that differs from relaxation toward equilibrium or a nonequilibrium steady state. To describe this {relaxation} process, we first define a ``tracking state'', a state that follows a time-dependent protocol.
\begingroup
Suppose that the protocol is also specified at past times, and consider the case where, for any fixed initial state $p$ with a finite second moment, the limit
\begin{align}
    \rho_t^{\rm tr}
    &=\lim_{s\to-\infty}\mathcal P_{t,s}p
    \label{eq:tracking_density_past_limit}
\end{align}
exists and is independent of $p$.
We refer to $\rho_t^{\rm tr}$ as the tracking state.
The tracking state obeys $\partial_t\rho_t^{\rm tr}=\mathcal L_t^*\rho_t^{\rm tr}$, whereas the instantaneous steady state $\rho_t^{\rm st}$ satisfies $\mathcal L_t^*\rho_t^{\rm st}=0$.
Thus, under time-dependent protocols, the instantaneous steady state generally  differs from the tracking state.
When the curvature condition~\eqref{eq:curvature_condition_excess} holds with positive $\kappa$, Proposition~\ref{prop:Wasserstein_contraction} gives
\begin{align}
    W_2(\mathcal P_{t,s}p,\rho_t^{\rm tr})
    &\leq e^{-\kappa(t-s)}W_2(p,\rho_s^{\rm tr}),
    \label{eq:tracking_forward_attraction}
\end{align}
where we used $\rho_t^{\rm tr}=\mathcal P_{t,s}\rho_s^{\rm tr}$.
Thus, for a fixed initial time $s$, states subject to the same driving approach the tracking state as $t\to\infty$.
\endgroup
\par
{
We now bound the MN excess EPR of the tracking state. Assume that the curvature condition~\eqref{eq:curvature_condition_excess} holds with $\kappa>0$, and denote the MN potential corresponding to $\rho_t^{\rm tr}$ by $\phi_t^{\rm MN,tr}$ and the excess EPR by $\dot\Sigma_t^{\rm MN,ex,tr}\coloneqq\|\bm\nabla\phi_t^{\rm MN,tr}\|_{\rho_t^{\rm tr}}^2$.
Applying Theorem~\ref{thm:MN_driven} on the interval $[t_0,t]$ and taking $t_0\to-\infty$ under the condition $e^{2\kappa t_0}\dot\Sigma_{t_0}^{\rm MN,ex,tr}\to0$, we obtain
\begin{align}
    \dot\Sigma_t^{\rm MN,ex,tr}
    \leq{}&
    2\int_{-\infty}^t e^{-2\kappa(t-s)}
    \left\langle\bm\nabla\phi_s^{\rm MN,tr},
    \partial_s\bm b_s\right\rangle_{\rho_s^{\rm tr}}\dd s.
    \label{eq:MN_periodic_bound}
\end{align}
Taking the same limit in Corollary~\ref{cor:MN_protocol_bound}, we further obtain
\begin{align}
    \sqrt{\dot\Sigma_t^{\rm MN,ex,tr}}
    &\leq\int_{-\infty}^t e^{-\kappa(t-s)}
    \|\partial_s\bm b_s\|_{\rho_s^{\rm tr}}\dd s
    \label{eq:MN_tracking_norm_bound}\\
    &\leq\frac{1}{\kappa}\sup_{s\leq t}
    \|\partial_s\bm b_s\|_{\rho_s^{\rm tr}}.
    \label{eq:MN_tracking_sup_bound}
\end{align}
If the right-hand side of Eq.~\eqref{eq:MN_tracking_sup_bound} is finite, we obtain an upper bound on the MN excess EPR of the tracking state in terms of the magnitude of the driving and the curvature lower bound.
}
\par
If the tracking state continues to evolve, the MN excess EPR generally does not vanish even after memory of the initial conditions is lost.
Equation~\eqref{eq:MN_periodic_bound} bounds the dissipation associated with the continuing evolution of the tracking state in terms of the driving history.
A periodic steady state under periodic driving~\cite{KoyukSeifert2019} is one example of a tracking state. There are also tracking states that are not periodic, such as the state that follows a trap moving at constant velocity.
Thus, Theorem~\ref{thm:MN_driven} describes dissipation during an unconventional relaxation process in which the system approaches a tracking state that itself continues to evolve.
This is possible because our framework allows for {time-dependent protocols}.

The behavior of dissipation in tracking states has been studied for harmonic traps~\cite{VanZonCohen2003,DechantSasaIto2022PRE} and in linear response near equilibrium~\cite{BrandnerSaitoSeifert2015}.
Our study can be viewed as bounding dissipation in tracking states under the assumption of a curvature condition, without assuming a harmonic potential or a state close to equilibrium.

{
\subsubsection{Remark on the Hatano--Sasa decomposition}
\label{subsubsec:HS_remark}

Here we make a remark on applying the Hatano--Sasa (HS) formulation, an important formulation that differs from that of Maes and Neto{\v{c}}n{\'y}.
The excess EPR in the HS decomposition equals the relative Fisher information with respect to the instantaneous steady state.
Using this correspondence, an upper bound on the HS excess EPR under time-dependent protocols can be derived from the estimates for the relative Fisher information~\cite{FengZuoLi2024}.
In this bound, a uniform positive lower bound on the Bakry--{\'E}mery curvature associated with the drift that reverses the velocity of the instantaneous steady current determines the decay rate, while the time dependence of the instantaneous steady state gives the correction due to driving.
We discuss this in Appendix~\ref{app:relative_fisher}.
}

\section{Examples}
\label{sec:examples}

{We numerically illustrate our bounds by considering overdamped Langevin systems in a confining potential. We set $\mu=D=\beta=1$ in what follows. 
The shape of the confining potential is specified by the function}
\begin{align}
    V_\lambda(\bm x)&=\frac12\bm x^{\mathsf T}A\bm x+\frac{\lambda}{4}|\bm x|^4.
    \label{eq:example_common_potential}
\end{align}
The positive-definite symmetric matrix $A$ specifies the strength and directions of harmonic confinement, while $\lambda$ specifies the strength of the quartic term.
The potential is given by $U_t(\bm x)=V_\lambda(\bm x-\bm c_t)$, where $\bm c_t$ is the trap center.
The initial state is $\rho_0(\bm x)\propto\exp[-U_0(\bm x)-\bm a\cdot(\bm x-\bm c_0)]$, obtained by {multiplying the Gibbs state by $\exp[-\bm a\cdot(\bm x-\bm c_0)]$ and normalizing}.
The numerical methods are described in Appendix~\ref{app:numerical_methods}.

\subsection{{Relaxation in a fixed trap}}
\label{subsubsec:example_MN_static}

\begin{figure*}[t]
    \centering
    \sbox0{\includegraphics[height=41mm]{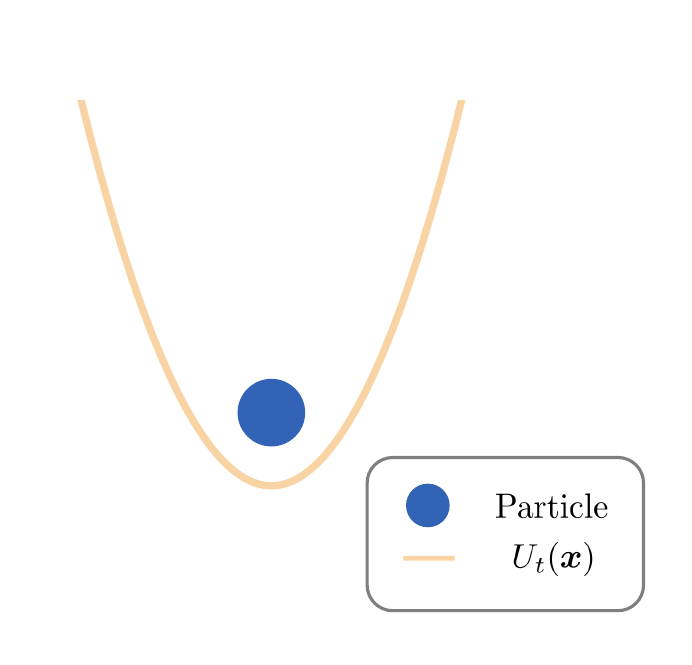}}
    \sbox2{\includegraphics[height=41mm]{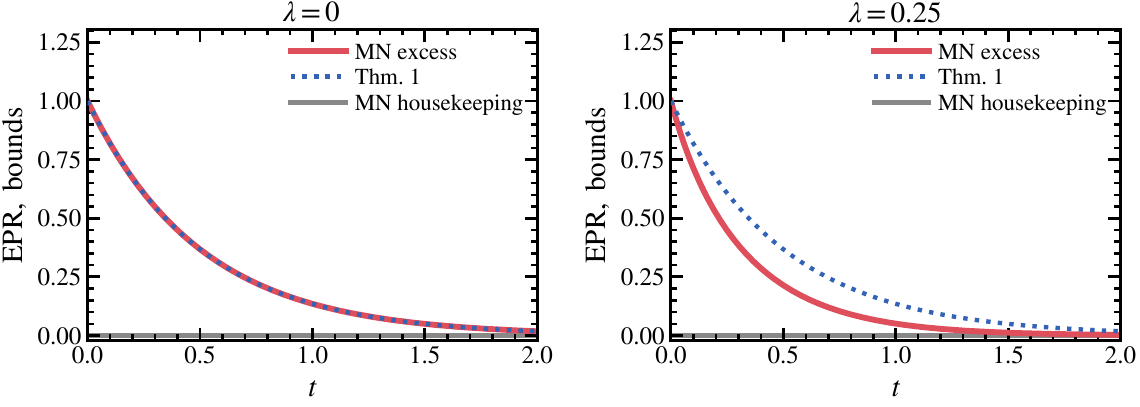}}
    \begin{tabular}{@{}l@{\hspace{5mm}}l@{}}
        \vtop{\hbox{\strut(a)}\vskip2mm\hbox{\usebox0}} &
        \vtop{\hbox{\strut(b)}\vskip2mm\hbox{\usebox2}}
    \end{tabular}
    \caption{
        MN excess EPR in a fixed trap and its upper bound.
        (a) Schematic of a one-dimensional trap with no nonconservative force.
        (b) Numerical results in the harmonic (left) and anharmonic (right) cases.
        The red solid lines show the MN excess EPR, and the gray solid lines show the MN housekeeping EPR.
        The blue dotted lines show the upper bound from Theorem~\ref{thm:MN_autonomous}.
        In the harmonic case, the red solid and blue dotted lines coincide.
        In (b), the housekeeping EPR is zero, so the excess EPR equals the total EPR.
    }
    \label{fig:example_MN}
\end{figure*}

We first consider the simplest case, a one-dimensional system with no nonconservative force, shown in Fig.~\ref{fig:example_MN}(a). Since the MN housekeeping EPR vanishes, the MN excess EPR equals the total EPR. We fix the trap center at $c_t=0$ and set $A=1$ in Eq.~\eqref{eq:example_common_potential}. The drift is then $b(x)=-x-\lambda x^3$, and the curvature is $\mathsf K(x)=1+3\lambda x^2$.
The optimal uniform lower bound on the curvature is $\kappa=1$, independent of $\lambda$.
We set $a=1$ in the initial distribution, which gives the initial state $\rho_0\propto e^{-U_0(x)-x}$.

Figure~\ref{fig:example_MN}(b) shows the MN excess and housekeeping EPRs for the harmonic and anharmonic cases, along with the upper bound~\eqref{eq:MN_autonomous_integrated} from Theorem~\ref{thm:MN_autonomous}. In both cases, the housekeeping EPR vanishes, confirming that the excess EPR equals the total EPR.
In the harmonic case in Fig.~\ref{fig:example_MN}(b), the excess EPR saturates the upper bound from Theorem~\ref{thm:MN_autonomous}. 
In the anharmonic case, the common curvature lower bound gives the same upper bound from Theorem~\ref{thm:MN_autonomous}, but the plot shows that the excess EPR lies below the bound from Theorem~\ref{thm:MN_autonomous} for $t>0$.
This decay of the excess EPR represents relaxation toward an equilibrium state in which the probability current vanishes and the total EPR becomes zero.

\subsection{Relaxation under a nonconservative force}
\label{subsubsec:example_MN_nonconservative}

\begin{figure*}[t]
    \centering
    \sbox0{\includegraphics[height=45mm]{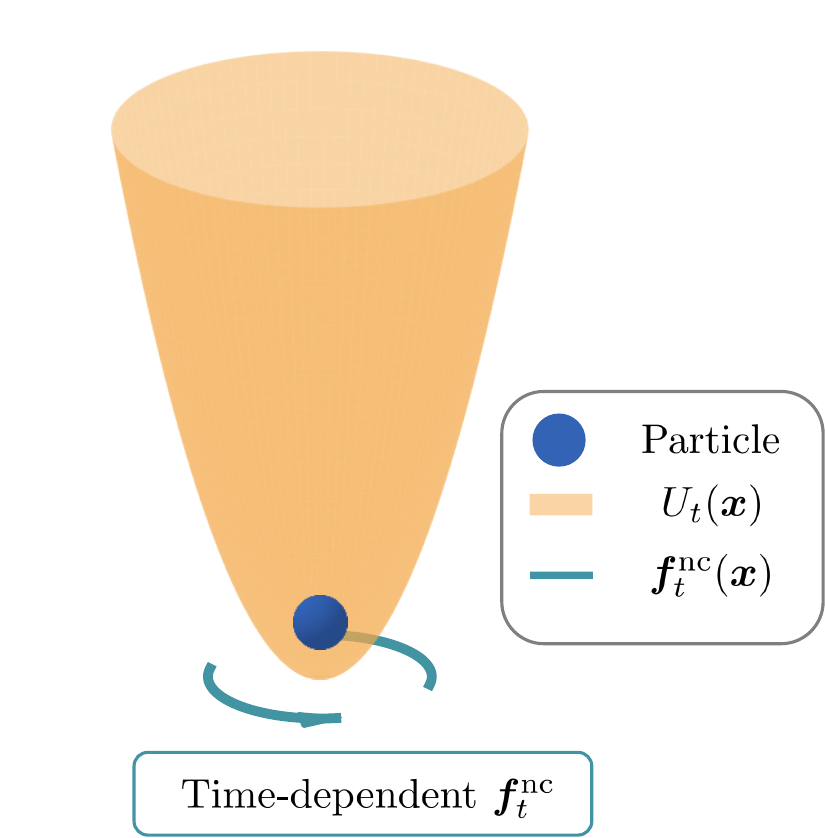}}
    \sbox2{\includegraphics[height=41mm]{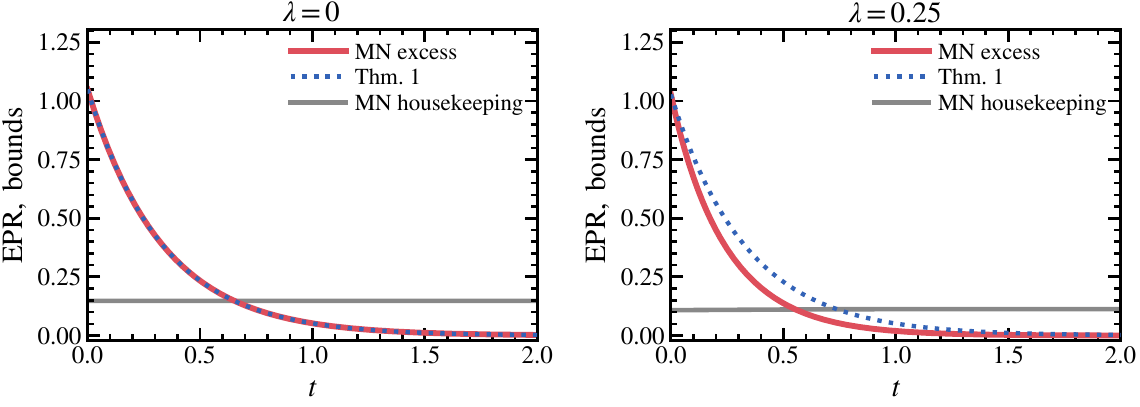}}
    \sbox4{\includegraphics[height=41mm]{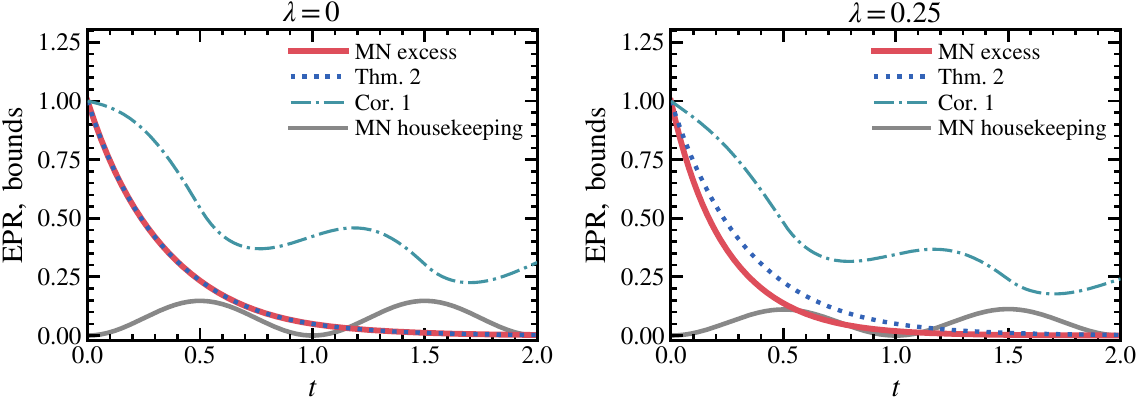}}
    \begin{minipage}[c]{\wd0}
        \raggedright
        \strut(a)\par\vspace{2mm}
        \usebox0
    \end{minipage}\hspace{5mm}%
    \begin{minipage}[c]{\wd2}
        \raggedright
        \strut(b)\par\vspace{2mm}
        \usebox2\par\vspace{4mm}
        \strut(c)\par\vspace{2mm}
        \usebox4
    \end{minipage}
    \caption{
        MN excess EPR with a nonconservative force and its upper bounds.
        (a) Schematic of a two-dimensional trap with a time-dependent nonconservative force.
        (b), (c) Numerical results in the harmonic (left) and anharmonic (right) cases for $\omega(t)=1/3$ and $\omega(t)=\sin(\pi t)/3$, respectively.
        The red solid lines show the MN excess EPR, and the gray solid lines show the MN housekeeping EPR.
        The blue dotted lines show the upper bounds from Theorem~\ref{thm:MN_autonomous} in (b) and Theorem~\ref{thm:MN_driven} in (c).
        The teal dot-dashed lines in (c) show the upper bound from Corollary~\ref{cor:MN_protocol_bound}.
        In the harmonic case, the red solid and blue dotted lines coincide.
    }
    \label{fig:example_MN_nonconservative}
\end{figure*}

We next consider a two-dimensional system with a nonconservative force, shown in Fig.~\ref{fig:example_MN_nonconservative}(a). We fix the trap center at $\bm c_t=0$ {and} set $A=3I_2/2$ in Eq.~\eqref{eq:example_common_potential}. We choose the nonconservative force as $\bm f_t^{\rm nc}(\bm x)=\omega(t)R\bm x$, where $R$ is a rotation matrix satisfying $R(x_1,x_2)^{\mathsf T}=(-x_2,x_1)^{\mathsf T}$. 
We consider both the time-independent and time-dependent cases, corresponding to $\omega(t)=\tfrac{1}{3}$ and $\omega(t)=\tfrac{1}{3}\sin(\pi t)$, respectively.
The rotational force acts along the level curves of the potential and has zero divergence, so the instantaneous steady state remains $\rho_t^{\rm st}\propto e^{-V_\lambda}$. Since the second term on the right-hand side of Eq.~\eqref{eq:BE_curvature_tensor} vanishes by the antisymmetry of $R$, the curvature is $\mathsf K_t(\bm x)=(3/2+\lambda|\bm x|^2)I_2+2\lambda\bm x\bm x^{\mathsf T}$, whose optimal uniform lower bound is $\kappa=3/2$. For the initial state, we set $\bm a=(1,0)^{\mathsf T}$.%

We first consider the time-independent case where $\omega(t)=1/3$. Figure~\ref{fig:example_MN_nonconservative}(b) shows the MN excess and housekeeping EPRs in the harmonic and anharmonic cases for $\omega(t)=1/3$, along with the upper bound~\eqref{eq:MN_autonomous_integrated} from Theorem~\ref{thm:MN_autonomous}.
In both cases, the housekeeping EPR is nonzero, so the total EPR does not equal the excess EPR.
In the harmonic case, the excess EPR coincides with the upper bound from Theorem~\ref{thm:MN_autonomous}, while in the anharmonic case it lies below the bound for $t>0$.
This decay of the excess EPR represents relaxation toward a nonequilibrium steady state $\rho_t^{\rm st}\propto e^{-V_\lambda}$ in which the probability current and the housekeeping EPR remain nonzero.

We next consider the time-dependent case where $\omega(t)=\frac{1}{3}\sin(\pi t)$. Figure~\ref{fig:example_MN_nonconservative}(c) shows the MN excess and housekeeping EPRs in the harmonic and anharmonic cases for $\omega(t)=\tfrac{1}{3}\sin(\pi t)$, along with the upper bounds~\eqref{eq:MN_driven_integrated} and \eqref{eq:MN_protocol_bound} from Theorem~\ref{thm:MN_driven} and Corollary~\ref{cor:MN_protocol_bound}, respectively.
Figure~\ref{fig:example_MN_nonconservative}(c) shows that, in the harmonic case, the excess EPR coincides with the upper bound from Theorem~\ref{thm:MN_driven}, while it lies below the upper bound from Corollary~\ref{cor:MN_protocol_bound} for $t>0$. In the anharmonic case, the excess EPR lies below both upper bounds from Theorem~\ref{thm:MN_driven} and Corollary~\ref{cor:MN_protocol_bound} for $t>0$.
Since the nonconservative force leaves the steady state unchanged, this process also represents relaxation toward the nonequilibrium steady state of the time-independent case, and the excess EPR decays with time.
In contrast, the upper bound~\eqref{eq:MN_protocol_bound} from Corollary~\ref{cor:MN_protocol_bound} uses only the magnitude $\|\partial_t\bm b_t\|_{\rho_t}$ of the time derivative of the drift, so it continues to oscillate under periodic driving and remains loose at long times.

\subsection{{Relaxation toward a tracking state}}
\label{subsubsec:example_MN_tracking}

\begin{figure*}[t]
    \centering
    \sbox0{\includegraphics[height=50mm]{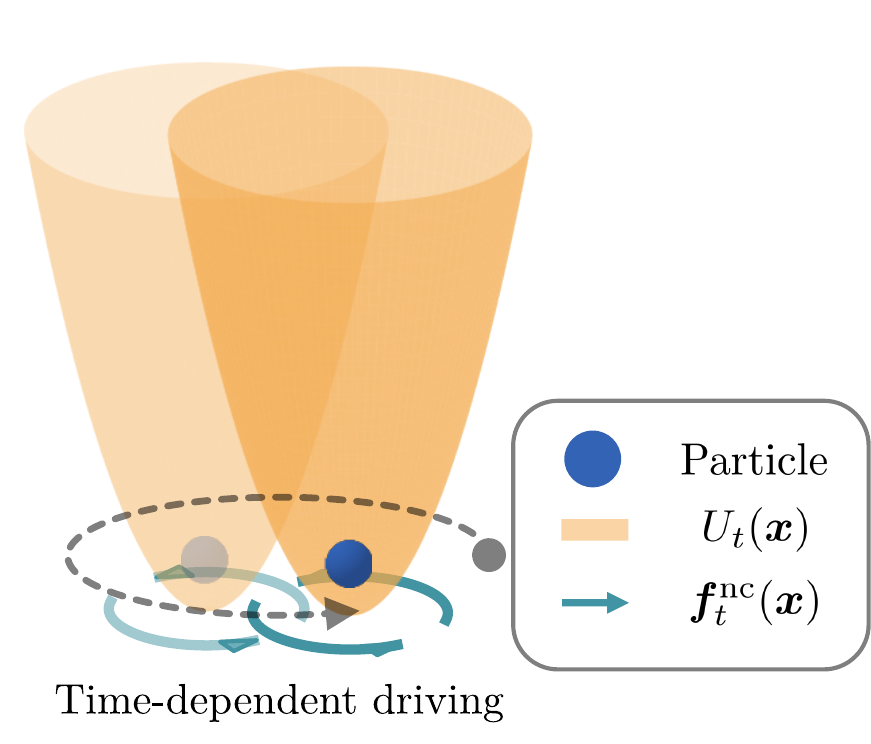}}
    \sbox2{\includegraphics[height=50mm]{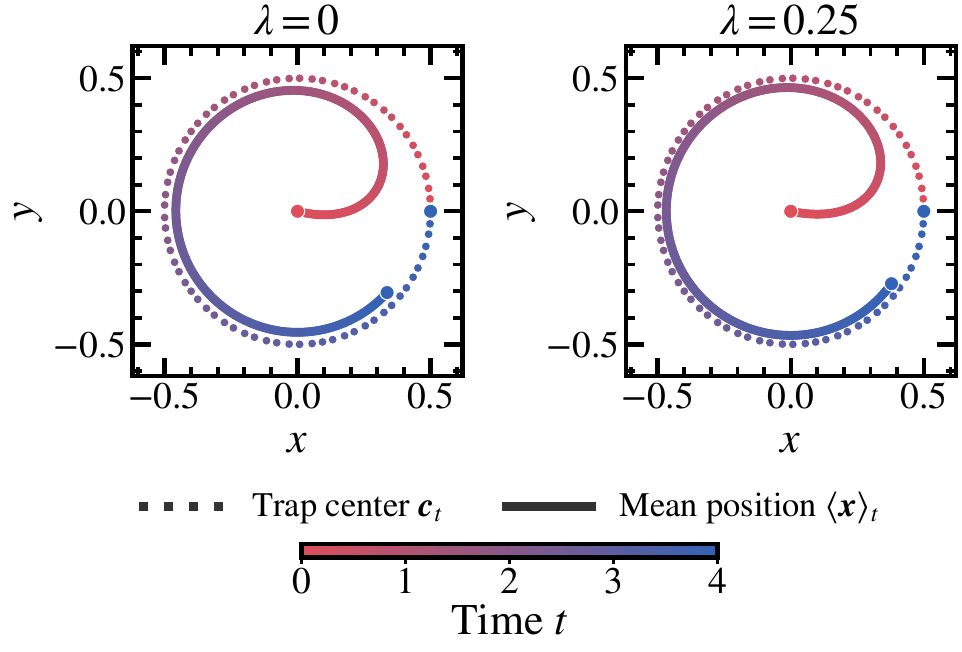}}
    \sbox4{\includegraphics[height=106mm]{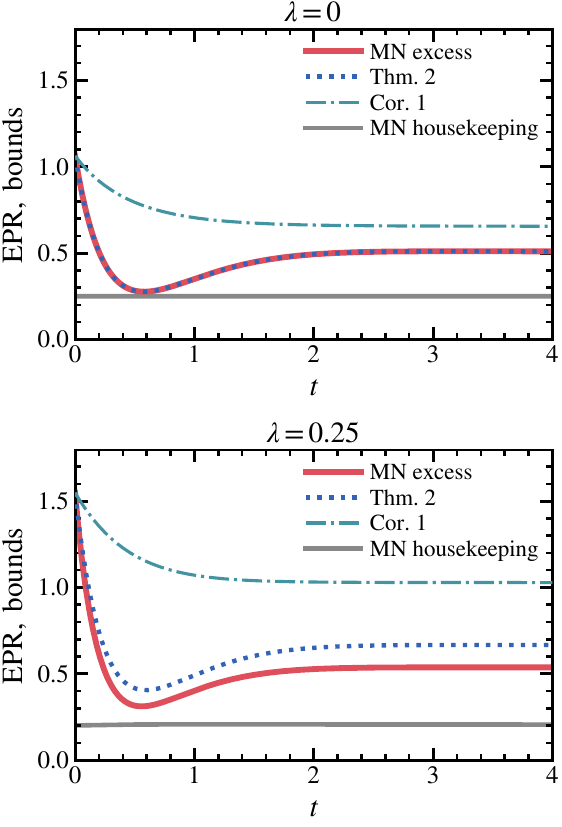}}
    \begin{minipage}[t]{\wd2}
        \vspace{0pt}
        \raggedright
        \strut(a)\par\vspace{2mm}
        \makebox[\linewidth][c]{\usebox0}\par\vspace{4mm}
        \strut(b)\par\vspace{2mm}
        \usebox2
    \end{minipage}\hspace{5mm}%
    \begin{minipage}[t]{\wd4}
        \vspace{0pt}
        \raggedright
        \strut(c)\par\vspace{2mm}
        \usebox4
    \end{minipage}
    \caption{
        Tracking a trap moving along a circular path.
        (a) Schematic of the moving trap.
        (b) Trajectories of the trap center $\bm c_t$ (dotted lines) and the mean position $\bm m_t=\langle\bm x\rangle_t$ (solid lines). The harmonic case is shown on the left and the anharmonic case on the right.
        (c) EPRs and upper bounds in the harmonic (top) and anharmonic (bottom) cases.
        The red solid lines show the MN excess EPR, the gray solid lines the MN housekeeping EPR, the blue dotted lines the upper bound from Theorem~\ref{thm:MN_driven}, and the teal dot-dashed lines the upper bound from Corollary~\ref{cor:MN_protocol_bound}.
        In the harmonic case, the red solid and blue dotted lines coincide.
    }
    \label{fig:example_MN_tracking}
\end{figure*}

We next consider the case in which both the conservative and nonconservative forces vary with time. We set $A=2I_2$ and place the common center of the trap and the rotational force $\bm f_t^{\rm nc}(\bm x)=R(\bm x-\bm c_t)/2$ at
\begin{align}
    \bm c_t
    &=\frac12\begin{pmatrix}\cos(\pi t/2)\\\sin(\pi t/2)\end{pmatrix}.
    \label{eq:example_MN_rotating_protocol}
\end{align}
The center moves around a circle of radius $1/2$ with period $4$ [Fig.~\ref{fig:example_MN_tracking}(a)]. 
Since the gradient of the rotational force is antisymmetric, the curvature is $\mathsf K_t(\bm x)=(2+\lambda|\bm x-\bm c_t|^2)I_2+2\lambda(\bm x-\bm c_t)(\bm x-\bm c_t)^{\mathsf T}$, whose optimal uniform lower bound is $\kappa=2$, independent of $\lambda$.
For both values $\lambda=0,\ 0.25$, we choose $\bm a$ in the initial state so that the initial mean position is at the origin.
Using the above setup, we numerically demonstrate that our bound can be used to evaluate dissipation in the tracking state that follows a time-dependent protocol.

Figure~\ref{fig:example_MN_tracking}(b) shows the trajectories of the trap center and the mean position in the harmonic and anharmonic cases.
In both cases, we observe a transition from an initial state with the mean position at the origin to a state which follows the trap center. 
In this tracking state, the mean position lags behind the trap center.

In the harmonic case, this phase lag can be obtained analytically.
Solving the Fokker--Planck equation in the harmonic case and taking the limit $s\to-\infty$ in Eq.~\eqref{eq:tracking_density_past_limit}, we obtain the Gaussian tracking state:
\begin{align}
    \rho_t^{\rm tr}(\bm x)
    &=\frac1\pi\exp[-|\bm x-\bm m_t^{\rm tr}|^2],
    \label{eq:example_MN_tracking_gaussian}
\end{align}
with mean position
\begin{align}
    \bm m_t^{\rm tr}
    &=\frac{\sqrt{17}}{2\sqrt{16+(\pi-1)^2}}
    \begin{pmatrix}
        \cos(\pi t/2-\theta)\\
        \sin(\pi t/2-\theta)
    \end{pmatrix},
    \label{eq:example_MN_tracking_mean}
\end{align}
where $\theta=\arctan[4\pi/(17-\pi)]>0$ is the phase lag relative to the trap center.
In contrast, the instantaneous steady state is $\rho_t^{\rm st}(\bm x)=\pi^{-1}\exp[-|\bm x-\bm c_t|^2]$.
The two states have the same covariance matrix $I_2/2$, but the instantaneous steady state is centered at $\bm c_t$, whereas the mean of the tracking state lags behind the trap center by $\theta$.

Figure~\ref{fig:example_MN_tracking}(c) shows the MN excess and housekeeping EPRs in the harmonic and anharmonic cases, along with the upper bound~\eqref{eq:MN_driven_integrated} from Theorem~\ref{thm:MN_driven} and the upper bound~\eqref{eq:MN_protocol_bound} from Corollary~\ref{cor:MN_protocol_bound}.
The tracking state continues to evolve with the moving trap, so the excess EPR can remain nonzero after relaxation.
In the harmonic case, the excess EPR approaches a positive constant, and the upper bound from Theorem~\ref{thm:MN_driven} coincides with the excess EPR at all times.
Since the MN excess velocity in the tracking state is $\dot{\bm m}_t^{\rm tr}$, Eq.~\eqref{eq:example_MN_tracking_mean} gives
\begin{align}
    \dot\Sigma_t^{\rm MN,ex,tr}
    &=\frac{17\pi^2}{16[16+(\pi-1)^2]}.
    \label{eq:example_MN_tracking_epr}
\end{align}
In the anharmonic case, the upper bound from Theorem~\ref{thm:MN_driven} is not saturated, but the upper bound and the excess EPR show similar relaxation behavior.

\section{Discussion}\label{sec:discussion}

{In this study, we have derived an upper bound that gives the relaxation time scale of the MN excess EPR in overdamped Langevin systems.}
The derivation is based on Wasserstein contraction: we bound the excess EPR by applying a time shift to an existing contraction inequality. First, for a fixed protocol, we have shown that a positive uniform lower bound $\kappa$ on the Bakry--{\'E}mery curvature associated with the system's time evolution gives an exponentially decaying upper bound on the MN excess EPR, with decay rate $2\kappa$ [Theorem~\ref{thm:MN_autonomous}].
For time-dependent protocols, we have derived the upper bound~\eqref{eq:MN_driven_integrated} [Theorem~\ref{thm:MN_driven}]. In this bound, the initial contribution and each contribution from past driving decay at the same rate $2\kappa$ for a curvature lower bound $\kappa>0$.
Here, the correction due to the time dependence of the protocol is given by the rate of change of the MN excess EPR when only the drift is varied while the state is held fixed.
{This allows us to quantitatively constrain the magnitude of the MN excess EPR at each time and its time evolution during relaxation, without assuming small amplitudes or slow driving.}
This bound provides a framework for describing how the dissipation rate can change over time in the presence of nonequilibrium steady currents or external driving.

We now discuss how the linear-response limits of our bounds relate to previous results on dissipation near equilibrium. Near equilibrium, the EPR is known to decrease monotonically when the protocol and response coefficients are held fixed~\cite{MaesNetocny2015}.
Although this monotonicity does not require uniformly positive curvature, using a positive curvature lower bound to estimate the relaxation rates determined by the Onsager matrix yields the near-equilibrium limit of the exponential decay bound in Theorem~\ref{thm:MN_autonomous} [see Appendix~\ref{app:Onsager_fixed_relaxation}].
By assuming a uniform curvature lower bound, we thus obtain a stronger constraint than monotonicity.
For time-dependent driving in the linear-response regime, we compare with existing expressions for the response in terms of the perturbation history~\cite{Miyake1959Relaxations}.
Applying the curvature bound to the resulting expression for the EPR yields the linear-response limit of Theorem~\ref{thm:MN_driven} [see Appendix~\ref{app:Onsager_driving}].
If we further assume slow driving, applying estimates for the inverse operator and curvature to the known expressions for the friction coefficient~\cite{SivakCrooks2012,SawchukSivak2026GlobalManifold} yields an upper bound on the friction coefficient that coincides with the limit of our inequality [see Appendix~\ref{app:Onsager_friction}].

{
Relaxation under a Bakry--{\'E}mery curvature condition has also been analyzed in Ref.~\cite{Auconi2026OttoVillani}.
That work uses the HWI inequality to provide a lower bound on the HS excess EPR and, under a positive curvature lower bound, derives exponential decay of the relative entropy.
Although the relative entropy is related to the excess EPR in the Hatano--Sasa decomposition, this estimate for the relative entropy does not yield an upper bound on the HS excess EPR.
However, in its Supplementary Material, the second time derivative of the relative entropy is bounded in terms of curvature.
Integrating this inequality over time yields the bound in Eq.~\eqref{eq:MN_autonomous_integrated} for the special case where the force is time-independent and conservative.
{In this work, we focus on bounding the MN excess EPR under arbitrary time-dependent forces, by using Wasserstein contraction, which is a different mathematical property that follows from a positive curvature lower bound.}
}

One direction for future research is to test our bound experimentally and examine its usefulness for designing protocols that reduce dissipation.
Possible experimental platforms include colloidal particles dragged by optical traps~\cite{LoosEtAl2024OptimalControl}, RC circuits driven by alternating currents~\cite{GrangerEtAl2015RCCircuit}, and torsional dynamics of DNA~\cite{LipfertEtAl2011FreelyOrbitingMagneticTweezers}.
On the theoretical side, a further challenge is to develop bounds that describe the relaxation of the excess EPR even without a uniform positive curvature lower bound, as in potentials with multiple wells. Another possible direction is to extend the analysis to underdamped Langevin processes and clarify how relaxation can be quantified in the presence of inertia.

\section*{Data availability}
The code used for the numerical simulations in this study is publicly available on GitHub at \url{https://github.com/nagase-rihito0707-star/curvature_falt_numerics}.

\begin{acknowledgments}
This work is supported by JST ERATO Grant Number~\mbox{JPMJER2302}, Japan.
R.N.\ is supported by the World-leading Innovative Graduate Study Program for Materials Research, Information, and Technology (MERIT-WINGS) of the University of Tokyo and by JSPS KAKENHI Grant Number~\mbox{JP26KJ0820}.
S.S.\ is supported by JSPS KAKENHI Grant Number \mbox{JP26K17047}.
A.T.\ is supported by JSPS KAKENHI Grant Number \mbox{JP24K21513}.
T.S.\ is supported by JST CREST Grant Number~\mbox{JPMJCR20C1} and by the Institute of AI and Beyond of the University of Tokyo.

R.N.\ used ChatGPT (OpenAI; GPT-6 Astra, GPT-6.2 Astra, and GPT-6.3 Astra) to assist with analytical calculations, writing code for numerical calculations, and drafting the manuscript.
R.N.\ independently verified all mathematical and numerical calculations generated by the AI.
The authors take full responsibility for all claims in this paper.
\end{acknowledgments}

\appendix

\section{{Proof of Proposition~\ref{prop:MN_time_shift}}}
\label{app:MN_time_shift_proof}

\begingroup
We prove the time shift in Wasserstein contraction.
First, for two distributions evolving under the same driving, Wasserstein contraction~\eqref{eq:OT_contraction} implies that the squared distance multiplied by $e^{2\kappa s}$ does not increase.
Thus, when both distributions $p_s^\epsilon,q_s^0$ at time $s$ evolve under the driving over the interval $[s,s+h]$, equality holds in Eq.~\eqref{eq:OT_contraction} at $h=0$. Hence, provided that the right derivative exists,
\begin{equation}
  \left.\frac{\mathrm{d}}{\mathrm{d} h}\left[e^{2\kappa h}
  W_2(\mathcal{P}_{s+h,s}p_s^\epsilon, \mathcal{P}_{s+h,s}q_s^0)^2\right]\right|_{h=0^+}\leq0,
\end{equation}
or equivalently,
\begin{multline}
  2\kappa W_2(p_s^\epsilon, q_s^0)^2 \\
  \leq -\frac{\mathrm{d}}{\mathrm{d} h}\left[W_2(\mathcal{P}_{s+h,s}p_s^\epsilon, \mathcal{P}_{s+h,s}q_s^0)^2\right]\Big|_{h=0^+}.
  \label{eq:contraction-rate}
\end{multline}
In the actual evolution, only $p$ evolves under the driving over the interval $[s+\epsilon,s+\epsilon+h]$.
We therefore examine how this quantity changes when the driving is shifted in time, using the identity
\begin{multline}
  e^{2\kappa t}W_2(p_t^\epsilon, q_t^0)^2-W_2(p, q)^2
  \\
  = \int_0^t\frac{\mathrm{d}}{\mathrm{d} s}
  \left[e^{2\kappa s}W_2(p_s^\epsilon, q_s^0)^2\right]\mathrm{d} s.
  \label{eq:w2-increment}
\end{multline}
{This identity holds when $W_2(p_s^\epsilon,q_s^0)$ is absolutely continuous in $s$, which is guaranteed by finite total entropy production for both evolutions over $[0,t]$~\cite{AmbrosioGigliSavare2008}.}
From Eq.~\eqref{eq:contraction-rate}, we obtain
\begin{equation}
  \frac{\mathrm{d}}{\mathrm{d} s} \left[e^{2\kappa s}W_2(p_s^\epsilon, q_s^0)^2\right]
  \leq e^{2\kappa s} \delta_{\epsilon}^{p^\epsilon_s,q^0_s}(s),
  \label{eq:rate-bound}
\end{equation}
where
\begin{equation}
  \delta_{\epsilon}^{p^\epsilon_s,q^0_s}(s) = 
  \begin{aligned}[t]
    &\frac{\mathrm{d}}{\mathrm{d} s} \left[W_2(p_s^\epsilon, q_s^0)^2\right] \\
    &- \frac{\mathrm{d}}{\mathrm{d} h} \left[W_2(\mathcal{P}_{s+h,s}p_s^\epsilon, \mathcal{P}_{s+h,s}q_s^0)^2\right]\Big|_{h=0^+}.  
  \end{aligned}
  \label{eq:delta-eps}
\end{equation}
Substituting Eq.~\eqref{eq:rate-bound} into Eq.~\eqref{eq:w2-increment} and dividing by $e^{2\kappa t}$, we obtain Eq.~\eqref{eq:MN_arbitrary_shift_integrated}.

It suffices to show that the right-hand side of Eq.~\eqref{eq:delta-eps} equals that of Eq.~\eqref{eq:MN_arbitrary_shift_source}.
To this end, we use the first variation formula~\eqref{eq:Wasserstein_first_variation} for the Wasserstein distance.
In general, suppose that two densities $p_s,q_s$ satisfy the continuity equations $\partial_s p_s=-\bm\nabla\cdot(p_s\bm u_s)$ and $\partial_s q_s=-\bm\nabla\cdot(q_s\bm w_s)$ for the velocity fields $\bm u_s,\bm w_s$, respectively.
{Applying the first variation formula~\cite{AmbrosioGigliSavare2008} to both $p_s$ and $q_s$, we obtain}
\begin{align}
    \frac{\dd}{\dd s}{W_2(p_s,q_s)}^2
    ={}&2\int(\bm x-\bm y)\notag\\
    &\quad\cdot[\bm u_s(\bm x)-\bm w_s(\bm y)]
    \dd\pi^{p_s,q_s}.
    \label{eq:Wasserstein_first_variation}
\end{align}
For fixed distributions, the rate of change is linear in the velocities, and the first and second terms on the right-hand side of Eq.~\eqref{eq:delta-eps} differ only in whether the drift is $\bm b_{s+\epsilon}(\bm x)$ or $\bm b_s(\bm x)$.
The first variation formula therefore gives Eq.~\eqref{eq:MN_arbitrary_shift_source}.

Conversely, when $\epsilon=0$, the right-hand side of Eq.~\eqref{eq:MN_arbitrary_shift_source} vanishes, and Eq.~\eqref{eq:MN_arbitrary_shift_integrated} gives the contraction~\eqref{eq:OT_contraction} under the same driving protocol.
If this holds for an arbitrary initial time, Eq.~\eqref{eq:curvature_condition_excess} follows from Proposition~\ref{prop:Wasserstein_contraction}.
\endgroup

{
\begingroup

\section{Alternative proof of \texorpdfstring{Theorems}{Theorems}~\ref{thm:MN_autonomous} and~\ref{thm:MN_driven} and proof of the equality conditions}
\label{app:MN_direct_proof}

In this appendix, we give an alternative proof of the upper bounds in Theorems~\ref{thm:MN_autonomous} and~\ref{thm:MN_driven} by directly calculating the time derivative of the MN excess EPR. We also derive the equality conditions.

We first consider a time-dependent drift and then specialize to the time-independent case at the end. The definition of the MN decomposition and Eq.~\eqref{eq:FP} give
\begin{align}
    \partial_t\rho_t
    &=-\bm\nabla\cdot(\rho_t\bm\nabla\phi_t^{\rm MN})
    \label{eq:app_MN_direct_continuity}\\
    &=\mathcal L_t^*\rho_t.
    \label{eq:app_MN_direct_FP}
\end{align}
From Eqs.~\eqref{eq:MN_excess_definition} and~\eqref{eq:app_MN_direct_continuity}, integration by parts gives $D\dot\Sigma_t^{\rm MN,ex}=\int\phi_t^{\rm MN}\partial_t\rho_t\dd\bm x$. Hence,
\begin{align}
    D\dot\Sigma_t^{\rm MN,ex}
    &=\int\left[2\phi_t^{\rm MN}\partial_t\rho_t
    -\rho_t|\bm\nabla\phi_t^{\rm MN}|^2\right]\dd\bm x.
    \label{eq:app_MN_direct_variational_identity}
\end{align}
Differentiating Eq.~\eqref{eq:app_MN_direct_variational_identity} with respect to time and integrating by parts, the terms containing $\partial_t\phi_t^{\rm MN}$ cancel by Eq.~\eqref{eq:app_MN_direct_continuity}, yielding
\begin{align}
    D\frac{\dd}{\dd t}\dot\Sigma_t^{\rm MN,ex}
    &=\int\left[2\phi_t^{\rm MN}\partial_t^2\rho_t
    -(\partial_t\rho_t)|\bm\nabla\phi_t^{\rm MN}|^2\right]\dd\bm x.
    \label{eq:app_MN_direct_density_second_derivative}
\end{align}
Differentiating Eq.~\eqref{eq:app_MN_direct_FP} and using Eq.~\eqref{eq:app_MN_direct_continuity} gives $\partial_t^2\rho_t=(\partial_t\mathcal L_t^*)\rho_t-\mathcal L_t^*\bm\nabla\cdot(\rho_t\bm\nabla\phi_t^{\rm MN})$, where $(\partial_t\mathcal L_t^*)\rho_t=-\bm\nabla\cdot(\rho_t\partial_t\bm b_t)$ follows from Eq.~\eqref{eq:physical_forward_generator}. Substituting this expression into the first term of Eq.~\eqref{eq:app_MN_direct_density_second_derivative} and Eq.~\eqref{eq:app_MN_direct_FP} into the second term, and using the adjoint relation and integration by parts, we obtain, after dividing by $D$,
\begin{align}
    \frac{\dd}{\dd t}\dot\Sigma_t^{\rm MN,ex}
    &=2\left\langle\bm\nabla\phi_t^{\rm MN},
    \partial_t\bm b_t\right\rangle_{\rho_t}\notag\\
    &\quad-\frac{2}{D}\int\rho_t\left[
    \frac12\mathcal L_t|\bm\nabla\phi_t^{\rm MN}|^2\right.\notag\\
    &\hspace{24mm}\left.-\bm\nabla\phi_t^{\rm MN}\cdot
    \bm\nabla(\mathcal L_t\phi_t^{\rm MN})\right]\dd\bm x.
    \label{eq:app_MN_direct_bochner_form}
\end{align}
Substituting the Bochner-type identity~\eqref{eq:BE_generator_identity} with $f=\phi_t^{\rm MN}$ into the square brackets in the second term on the right-hand side of Eq.~\eqref{eq:app_MN_direct_bochner_form}, we obtain
\begin{align}
    \frac{\dd}{\dd t}\dot\Sigma_t^{\rm MN,ex}
    &=-2\left\langle\bm\nabla\phi_t^{\rm MN},
    \mathsf K_t\bm\nabla\phi_t^{\rm MN}\right\rangle_{\rho_t}\notag\\
    &\quad-2\int\rho_t
    \operatorname{tr}[(\operatorname{Hess}\phi_t^{\rm MN})^2]\dd\bm x\notag\\
    &\quad+2\left\langle\bm\nabla\phi_t^{\rm MN},
    \partial_t\bm b_t\right\rangle_{\rho_t}.
    \label{eq:app_MN_direct_identity}
\end{align}
The first, second, and third terms on the right-hand side of Eq.~\eqref{eq:app_MN_direct_identity} represent the contributions from curvature, the spatial variation of the excess velocity, and the time dependence of the drift, respectively.

Using the curvature condition~\eqref{eq:curvature_condition_excess} in Eq.~\eqref{eq:app_MN_direct_identity}, dropping the nonpositive Hessian term, and multiplying by the integrating factor $e^{2\kappa t}$, we obtain
\begin{align}
    \frac{\dd}{\dd t}\left(e^{2\kappa t}\dot\Sigma_t^{\rm MN,ex}\right)
    &\leq2e^{2\kappa t}
    \left\langle\bm\nabla\phi_t^{\rm MN},
    \partial_t\bm b_t\right\rangle_{\rho_t}.
    \label{eq:app_MN_direct_integrating_factor}
\end{align}
Integrating Eq.~\eqref{eq:app_MN_direct_integrating_factor} over time from $0$ to $t$ and multiplying by $e^{-2\kappa t}$ gives the upper bound~\eqref{eq:MN_driven_integrated} in Theorem~\ref{thm:MN_driven}. Setting $\partial_t\bm b_t=0$ then gives the upper bound~\eqref{eq:MN_autonomous_integrated} in Theorem~\ref{thm:MN_autonomous}. These inequalities hold for $\kappa\in\mathbb R$, and the exponential factor describes decay when $\kappa>0$. By continuity in time, equality in either upper bound at $t>0$ holds if and only if the curvature bound is saturated in the direction of the excess velocity and the Hessian term vanishes throughout $[0,t]$, yielding the equality conditions~\eqref{eq:MN_driven_equality_hessian} and~\eqref{eq:MN_driven_equality_conditions} of Theorem~\ref{thm:MN_driven} and~\eqref{eq:MN_autonomous_equality_hessian} and~\eqref{eq:MN_autonomous_equality_conditions} of Theorem~\ref{thm:MN_autonomous}.
\endgroup

}

{
\section{Upper bound on the excess EPR in the Hatano--Sasa decomposition}
\label{app:relative_fisher}

In this appendix, we formulate the Hatano--Sasa (HS) decomposition and derive an upper bound on the HS excess EPR from the estimate for the relative Fisher information obtained by Feng et al.~\cite{FengZuoLi2024}.
Finally, in the absence of nonconservative forces, we derive the bounds in Eqs.~\eqref{eq:conservative_driven_bound} and~\eqref{eq:MN_autonomous_integrated} for the total EPR from this estimate.

\subsection{Hatano--Sasa decomposition}
\label{subsubsec:HS_excess_housekeeping}

We first introduce the Hatano--Sasa (HS) decomposition~\cite{HatanoSasa2001,GeQian2010,EspositoVanDenBroeck2010ME,VanDenBroeckEsposito2010FP}.
As a preliminary step, we consider Eq.~\eqref{eq:FP} with the force held fixed at its value at time $t$, and assume that the corresponding instantaneous steady state $\rho_t^{\rm st}$ exists and is normalized.
In the absence of nonconservative forces, i.e., when $\bm f_t^{\rm nc}(\bm x)=0$, this is the equilibrium state $\rho_t^{\rm eq}(\bm x)\propto\exp[-\beta U_t(\bm x)]$, given by the Boltzmann distribution. In this state, the probability current $\bm J_t(\bm x)={\rho_t(\bm x)\bm v_t(\bm x)}$ vanishes at every point.
In contrast, in the presence of nonconservative forces, the nonequilibrium steady state $\rho_t^{\rm st}(\bm x)$ is determined by
\begin{align}
    0&=-\bm\nabla\cdot\left[{\rho_t^{\rm st}(\bm x)\bm v_t^{\rm st}(\bm x)}\right],
    \label{eq:FP_st}\\
    \bm v_t^{\rm st}(\bm x)
    &=\bm b_t(\bm x)-D\bm\nabla\ln\rho_t^{\rm st}(\bm x).
    \label{eq:velocity_st}
\end{align}
The steady current $\bm J_t^{\rm st}(\bm x)={\rho_t^{\rm st}(\bm x)\bm v_t^{\rm st}(\bm x)}$ generally remains nonzero.

Next, we decompose the local mean velocity into the steady velocity and a component describing the deviation from the instantaneous steady state.
The difference between the velocity $\bm v_t(\bm x)$ and the steady velocity $\bm v_t^{\rm st}(\bm x)$ can be written as the gradient $\bm v_t(\bm x)-\bm v_t^{\rm st}(\bm x)=\bm\nabla\phi_t^{\rm HS}(\bm x)$ of the potential
\begin{align}
    \phi_t^{\rm HS}(\bm x)
    &\coloneqq D\ln\frac{\rho_t^{\rm st}(\bm x)}{\rho_t(\bm x)}.
    \label{eq:HS_excess_potential}
\end{align}
Writing the local mean velocity as $\bm v_t=\bm\nabla\phi_t^{\rm HS}+\bm v_t^{\rm st}$, we obtain the orthogonality relation $\langle\bm\nabla\phi_t^{\rm HS},\bm v_t^{\rm st}\rangle_{\rho_t}=0$ by integration by parts using the stationarity condition~\eqref{eq:FP_st}.
This gives the HS decomposition of the EPR,
\begin{align}
    \dot\Sigma_t
    &=\dot\Sigma_t^{\rm HS,ex}+\dot\Sigma_t^{\rm HS,hk},
    \label{eq:HS_epr_decomposition}\\
    \dot\Sigma_t^{\rm HS,ex}
    &\coloneqq\left\|\bm\nabla\phi_t^{\rm HS}\right\|_{\rho_t}^2,
    \label{eq:HS_excess_definition}\\
    \dot\Sigma_t^{\rm HS,hk}
    &\coloneqq\left\|\bm v_t^{\rm st}\right\|_{\rho_t}^2.
    \label{eq:HS_housekeeping_definition}
\end{align}
The first term on the right-hand side of Eq.~\eqref{eq:HS_epr_decomposition} is called the HS excess EPR and represents the cost associated with relaxation to the instantaneous steady state.
The second term is called the HS housekeeping EPR and represents the cost of maintaining the instantaneous steady current.
In the absence of nonconservative forces, $\bm v_t^{\rm st}=0$, so the HS housekeeping EPR vanishes.

\subsection{Upper bound from relative Fisher information}

To evaluate the HS excess EPR, we introduce the relative Fisher information for two general probability densities $p,q$.
We define the relative Fisher information of $p$ with respect to $q$, weighted by the constant isotropic diffusion coefficient $D$ of our setting, as
\begin{align}
    I^{\rm rel}(p\|q)
    &\coloneqq D\int_{\mathbb R^d}p\left|\bm\nabla\ln\frac{p}{q}\right|^2\dd\bm x.
    \label{eq:app_relative_fisher_definition}
\end{align}
Here, the gradient is taken with respect to position $\bm x$.
Equation~\eqref{eq:app_relative_fisher_definition} is the definition of relative Fisher information given by Feng et al.~\cite{FengZuoLi2024} for the special case of constant isotropic diffusion considered here.
Setting $p=\rho_t$ and $q=\rho_t^{\rm st}$, and writing $I_t^{\rm rel}\coloneqq I^{\rm rel}(\rho_t\|\rho_t^{\rm st})$, Eqs.~\eqref{eq:HS_excess_definition} and~\eqref{eq:HS_excess_potential} give
\begin{align}
    \dot\Sigma_t^{\rm HS,ex}&=I_t^{\rm rel}.
    \label{eq:app_epr_relative_fisher}
\end{align}

We now state the estimate of Feng et al.~\cite{FengZuoLi2024} in our setting.
Under Eq.~\eqref{eq:FP} and the instantaneous stationarity condition~\eqref{eq:FP_st}, if the matrix inequality
\begin{align}
    &-D\operatorname{Hess}\ln\rho_s^{\rm st}
    +\operatorname{sym}(\bm\nabla\bm v_s^{\rm st})\notag\\
    &\qquad\geq\kappa^{\rev}I_d
    \label{eq:app_fisher_matrix_bound}
\end{align}
holds for all times $s$ in the interval $[0,t]$ and positions $\bm x$, the relative Fisher information satisfies
\begin{align}
    I_t^{\rm rel}
    \leq{}&e^{-2\kappa^{\rev}t}I_0^{\rm rel}\notag\\
    &+2D\int_0^t e^{-2\kappa^{\rev}(t-s)}\notag\\
    &\quad\times\int_{\mathbb R^d}\rho_s
    \bigl[\Delta\partial_s\ln\rho_s^{\rm st}\notag\\
    &\qquad+\bm\nabla\ln\rho_s^{\rm st}\cdot
    \bm\nabla\partial_s\ln\rho_s^{\rm st}\bigr]\dd\bm x\dd s.
    \label{eq:app_fisher_density_bound}
\end{align}
We do not assume that the lower bound $\kappa^{\rev}$ is positive.

We express the left-hand side of Eq.~\eqref{eq:app_fisher_matrix_bound} as the curvature associated with a drift.
For the drift $\bm b_s^{\rev}\coloneqq\bm b_s-2\bm v_s^{\rm st}$, which reverses the velocity of the instantaneous steady current, Eq.~\eqref{eq:velocity_st} gives the curvature
\begin{align}
    \mathsf K_s^{\rev}
    &\coloneqq-\operatorname{sym}(\bm\nabla\bm b_s^{\rev})
    \label{eq:auxiliary_excess_curvature}\\
    &=-D\operatorname{Hess}\ln\rho_s^{\rm st}
      +\operatorname{sym}(\bm\nabla\bm v_s^{\rm st}).
    \label{eq:app_fisher_curvature_matrix}
\end{align}
Thus, Eq.~\eqref{eq:app_fisher_matrix_bound} is equivalent to the curvature condition $\mathsf K_s^{\rev}\geq\kappa^{\rev}I_d$.

Next, we express the second term on the right-hand side of Eq.~\eqref{eq:app_fisher_density_bound} in terms of the HS excess velocity.
Using Eq.~\eqref{eq:HS_excess_potential} for the state $\rho_s$ and integrating by parts the term containing $\bm\nabla\rho_s$, we obtain
\begin{align}
    &\bigl\langle\bm\nabla\phi_s^{\rm HS},
      D\bm\nabla\partial_s\ln\rho_s^{\rm st}\bigr\rangle_{\rho_s}\notag\\
    &\quad=D\int_{\mathbb R^d}\rho_s
    \bigl[\Delta\partial_s\ln\rho_s^{\rm st}\notag\\
    &\hspace{25mm}+\bm\nabla\ln\rho_s^{\rm st}\cdot
    \bm\nabla\partial_s\ln\rho_s^{\rm st}\bigr]\dd\bm x.
    \label{eq:HS_reversed_source_average}
\end{align}
Substituting Eq.~\eqref{eq:app_epr_relative_fisher} into the left-hand side and the first term on the right-hand side of Eq.~\eqref{eq:app_fisher_density_bound}, and Eq.~\eqref{eq:HS_reversed_source_average} into the second term on its right-hand side, we obtain the upper bound on the HS excess EPR,
\begin{align}
    \dot\Sigma_t^{\rm HS,ex}
    \leq{}&e^{-2\kappa^{\rev}t}\dot\Sigma_0^{\rm HS,ex}\notag\\
    &+2\int_0^t e^{-2\kappa^{\rev}(t-s)}
    \bigl\langle\bm\nabla\phi_s^{\rm HS},\notag\\
    &\hspace{28mm}D\bm\nabla\partial_s\ln\rho_s^{\rm st}
    \bigr\rangle_{\rho_s}\dd s.
    \label{eq:HS_reversed_integrated_bound}
\end{align}
In Eq.~\eqref{eq:HS_reversed_integrated_bound}, the initial contribution and the contributions from past driving are weighted by $e^{-2\kappa^{\rev}t}$ and $e^{-2\kappa^{\rev}(t-s)}$, respectively. The first term on the right-hand side depends on $\dot\Sigma_0^{\rm HS,ex}$, and the second arises from the time dependence of the instantaneous steady state.
The expression in square brackets on the right-hand side of Eq.~\eqref{eq:HS_reversed_source_average} can be computed from the instantaneous steady state and its time derivative alone, so evaluating the correction only requires the average of this function with respect to $\rho_s$.

We consider the case in which the instantaneous steady state is time-independent, including the case of a time-independent protocol.
In this case, the second term on the right-hand side of Eq.~\eqref{eq:HS_reversed_integrated_bound} vanishes, giving
\begin{align}
    \dot\Sigma_t^{\rm HS,ex}
    &\leq e^{-2\kappa^{\rev}t}\dot\Sigma_0^{\rm HS,ex}.
    \label{eq:HS_reversed_static_bound}
\end{align}
If $\kappa^{\rev}>0$, exponential decay of the HS excess EPR is guaranteed.
A steady current may still be present, and the effect of its stretching and compression is included in the second term on the right-hand side of Eq.~\eqref{eq:app_fisher_curvature_matrix}.

Finally, we specialize to the case with no nonconservative force.
In this case, the instantaneous steady state coincides with the equilibrium state $\rho_s^{\rm eq}(\bm x)=e^{-\beta U_s(\bm x)}/\int_{\mathbb R^d}e^{-\beta U_s(\bm y)}\dd\bm y$, and $\bm v_s^{\rm st}=0$.
Thus, the gradient in Eq.~\eqref{eq:HS_excess_potential} equals $\bm v_s$, and $\dot\Sigma_s^{\rm HS,ex}$ in Eq.~\eqref{eq:HS_excess_definition} coincides with the total EPR.
The curvature in Eq.~\eqref{eq:auxiliary_excess_curvature} becomes $\mathsf K_s^{\rev}=\mu\operatorname{Hess}U_s$.
Since the normalization constant in the expression for the equilibrium state is independent of position, using $D\beta=\mu$ gives
\begin{align}
    D\bm\nabla\partial_s\ln\rho_s^{\rm eq}
    &=-D\beta\bm\nabla\partial_s U_s
    \label{eq:app_fisher_conservative_driving}\\
    &=\partial_s\bm b_s.
    \label{eq:app_fisher_conservative_drift}
\end{align}
Taking $\kappa^{\rev}=\kappa$ for the curvature lower bound and substituting Eq.~\eqref{eq:app_fisher_conservative_drift} into the second term on the right-hand side of Eq.~\eqref{eq:HS_reversed_integrated_bound}, we obtain the time-dependent upper bound~\eqref{eq:conservative_driven_bound} in the absence of nonconservative forces.
If, in addition, $\partial_s U_s=0$, the second term on the right-hand side of Eq.~\eqref{eq:conservative_driven_bound} vanishes, giving the bound in Eq.~\eqref{eq:MN_autonomous_integrated} for the total EPR.
This corresponds to the known exponential decay of the relative Fisher information with respect to the equilibrium state~\cite{BakryEmery1985,ArnoldEtAl2001}.
}

\section{Linear response limit and relation to previous work}
\label{app:Onsager_linear_response}

In this appendix, we expand our upper bounds on the EPR near equilibrium and examine their relation to previous work on linear response.
We first discuss EPR monotonicity under a time-independent protocol, then the response to time-dependent driving, and finally the friction coefficient for slow driving.

We first express linear response in the absence of nonconservative forces in our notation.
Let the potential be a function $U_{\bm\lambda}(\bm x)$ of the control parameters $\bm\lambda$, and let the equilibrium state be $\rho_{\bm\lambda}^{\rm eq}(\bm x)\coloneqq e^{-\beta U_{\bm\lambda}(\bm x)}/\int_{\mathbb R^d}e^{-\beta U_{\bm\lambda}(\bm z)}\dd\bm z$.
We fix the reference parameter value $\bm\lambda_0$ and consider the case in which both the deviation of the state from the reference equilibrium state $\rho_0^{\rm eq}\coloneqq\rho_{\bm\lambda_0}^{\rm eq}$ and the change $\delta\bm\lambda_t\coloneqq\bm\lambda_t-\bm\lambda_0$ in the control parameters are small.
Below, we retain the response of the state to first order and the EPR to second order, and use equality signs for relations at these orders. We do not assume slow driving at this stage.

To express changes in the state in terms of coefficients, we use a complete basis $e_a(\bm x)$ satisfying $\int\rho_0^{\rm eq}e_a\dd\bm x=0$ and $\int\rho_0^{\rm eq}e_ae_b\dd\bm x=\delta_{ab}${, where $\delta_{ab}$ is the Kronecker delta}.
We expand $\rho_t/\rho_0^{\rm eq}-1=\sum_a y_a(t)e_a$ and express the change in the instantaneous equilibrium state $\rho_t^{\rm eq}\coloneqq\rho_{\bm\lambda_t}^{\rm eq}$ as $R\delta\bm\lambda_t$.
The matrix elements are $R_{ai}\coloneqq\int\rho_0^{\rm eq}e_a\partial_{\lambda_i}\ln\rho_{\bm\lambda}^{\rm eq}\dd\bm x$, where $i$ labels the components of the control parameters. All derivatives with respect to the parameters in this appendix are evaluated at $\bm\lambda=\bm\lambda_0$.
Thus, $\bm q_t\coloneqq\bm y_t-R\delta\bm\lambda_t$ represents the deviation of the state from the instantaneous equilibrium state.

We now derive the response to this deviation of the state.
Substituting the local mean velocity expanded to first order, $\bm v_t=-D\sum_a q_a(t)\bm\nabla e_a$, into the Fokker--Planck equation~\eqref{eq:FP}, multiplying by $e_a$, and integrating by parts, we obtain
\begin{align}
    \dot{\bm y}_t&=-L\bm q_t.
    \label{eq:app_onsager_response}
\end{align}
Here, $L_{ab}\coloneqq D\int\rho_0^{\rm eq}\bm\nabla e_a\cdot\bm\nabla e_b\dd\bm x$. The matrices $L$ and $R$ are time-independent and evaluated at the reference equilibrium state, and $L$ is symmetric.
Since expanding the relative entropy to second order gives $D_{\rm KL}(\rho_t\|\rho_t^{\rm eq})=\bm q_t^{\mathsf T}\bm q_t/2$, Eq.~\eqref{eq:app_onsager_response} corresponds to the Onsager relation~\cite{Onsager1931I,Onsager1931II} between the thermodynamic force $-\bm q_t$ and the current $\dot{\bm y}_t$.

We next express the dissipation due to this response.
When the nonconservative force vanishes, both the MN and HS excess EPRs coincide with the total EPR. Thus, from Eqs.~\eqref{eq:EP_norm} and \eqref{eq:app_onsager_response}, we obtain
\begin{align}
    \dot\Sigma_t
    &=\bm q_t^{\mathsf T}L\bm q_t
    \label{eq:app_onsager_dissipation_force}\\
    &=\dot{\bm y}_t^{\mathsf T}L^{-1}\dot{\bm y}_t.
    \label{eq:app_onsager_dissipation}
\end{align}
The inverse is taken on the subspace excluding the constant mode.

\subsection{Fixed protocol: Monotonicity and spectral gap}
\label{app:Onsager_fixed_relaxation}

We first compare the exponential decay bound in Theorem~\ref{thm:MN_autonomous} with the EPR expressed in terms of the relaxation spectrum~\cite{Miyake1959Relaxations}.
For a fixed protocol, substituting the solution $\bm q_t=e^{-Lt}\bm q_0$ of Eq.~\eqref{eq:app_onsager_response} into Eq.~\eqref{eq:app_onsager_dissipation_force}, we obtain
\begin{align}
    \dot\Sigma_t
    &=\bm q_0^{\mathsf T}Le^{-2Lt}\bm q_0.
    \label{eq:app_onsager_spectral_representation}
\end{align}
Equation~\eqref{eq:app_onsager_spectral_representation} is the representation of the EPR in terms of relaxation modes~\cite{Miyake1959Relaxations}, written in the coordinates of this appendix.
For a discrete spectrum, each mode contributes a nonnegative term whose decay rate is twice that of the mode, because the EPR is quadratic in $\bm q_t$.

To estimate the decay rate of the EPR, we first differentiate Eq.~\eqref{eq:app_onsager_dissipation_force} using $\dot{\bm q}_t=-L\bm q_t$:
\begin{align}
    \frac{\dd}{\dd t}\dot\Sigma_t
    &=-2\bm q_t^{\mathsf T}L^2\bm q_t
    \label{eq:app_onsager_decay_identity}\\
    &\leq0.
    \label{eq:app_onsager_monotonicity}
\end{align}
Equation~\eqref{eq:app_onsager_monotonicity} agrees with the known monotonicity of the EPR for fixed symmetric coefficients relating thermodynamic forces to currents~\cite{MaesNetocny2015}.
Here, evaluating the EPR to second order amounts to evaluating the coefficient $D\rho$ at $D\rho_0^{\rm eq}$.

We now relate the relaxation spectrum to the curvature lower bound.
Let $r_{\rm gap}>0$ denote the spectral gap, defined as the bottom of the spectrum of $L$ with the constant mode excluded.
For the potential $U_{\bm\lambda_0}$, a uniform lower bound $\kappa>0$ on the Bakry--{\'E}mery curvature is expressed as $\mu\operatorname{Hess}U_{\bm\lambda_0}(\bm x)\geq\kappa I_d$.
The definition of $r_{\rm gap}$ and the Poincar\'e inequality implied by this curvature condition~\cite{BakryGentilLedoux2014} give, respectively,
\begin{align}
    L&\geq r_{\rm gap}I
    \label{eq:app_onsager_gap_spectral}\\
    &\geq\kappa I,
    \label{eq:app_onsager_gap_bound}
\end{align}
where $I$ is the identity matrix acting on the coefficients in the basis.
Thus, the curvature lower bound guarantees $r_{\rm gap}\geq\kappa$.

We apply Eqs.~\eqref{eq:app_onsager_gap_spectral} and \eqref{eq:app_onsager_gap_bound} to the quadratic form on the right-hand side of Eq.~\eqref{eq:app_onsager_decay_identity}.
Using Eq.~\eqref{eq:app_onsager_dissipation_force}, we obtain
\begin{align}
    \bm q_t^{\mathsf T}L^2\bm q_t
    &\geq r_{\rm gap}\dot\Sigma_t
    \label{eq:app_onsager_quadratic_gap}\\
    &\geq\kappa\dot\Sigma_t.
    \label{eq:app_onsager_quadratic_bound}
\end{align}
Substituting Eqs.~\eqref{eq:app_onsager_quadratic_gap} and \eqref{eq:app_onsager_quadratic_bound} into Eq.~\eqref{eq:app_onsager_decay_identity} and integrating with the respective integrating factors, we obtain
\begin{align}
    \dot\Sigma_t
    &\leq e^{-2r_{\rm gap}t}\dot\Sigma_0
    \label{eq:app_onsager_spectral_bound}\\
    &\leq e^{-2\kappa t}\dot\Sigma_0.
    \label{eq:app_onsager_autonomous_bound}
\end{align}
Reference~\cite{Miyake1959Relaxations} expresses the EPR in linear response in terms of relaxation modes, as in Eq.~\eqref{eq:app_onsager_spectral_representation}.
Bounding the relaxation rate of each mode from below by $r_{\rm gap}$ yields Eq.~\eqref{eq:app_onsager_spectral_bound}.
Using $r_{\rm gap}\geq\kappa$ further gives Eq.~\eqref{eq:app_onsager_autonomous_bound}, the linear-response limit of Eq.~\eqref{eq:MN_autonomous_integrated} in Theorem~\ref{thm:MN_autonomous}.
Thus, this limit follows from the EPR representation in Ref.~\cite{Miyake1959Relaxations} by bounding the relaxation rate of each mode from below by $r_{\rm gap}$ and then using $r_{\rm gap}\geq\kappa$ [Eqs.~\eqref{eq:app_onsager_gap_spectral} and \eqref{eq:app_onsager_gap_bound}].
The same estimate applies to the explicit EPR for small perturbations in a harmonic potential~\cite{Giordano2021EntropyOnsagerRelaxation}.

The upper bounds in Eqs.~\eqref{eq:app_onsager_spectral_bound} and \eqref{eq:app_onsager_autonomous_bound} coincide when $r_{\rm gap}=\kappa$.
When $r_{\rm gap}>\kappa$, the {upper bound in Eq.}~\eqref{eq:app_onsager_spectral_bound} is tighter within linear response for $t>0$ and $\dot\Sigma_0>0$.
Equation~\eqref{eq:app_onsager_spectral_bound} also holds when a positive spectral gap is established without a positive curvature lower bound.
Theorem~\ref{thm:MN_autonomous}, however, applies beyond linear response and also allows nonconservative forces, provided that {the curvature condition~\eqref{eq:curvature_condition_excess}} holds.

\subsection{Time-dependent driving: Correction and response to the driving history}
\label{app:Onsager_driving}

We next consider a time-dependent protocol $\bm\lambda_t$ and derive the linear-response limit of Theorem~\ref{thm:MN_driven} from the expression for the EPR in linear response.
When the instantaneous equilibrium state changes with time, $\bm q_t=\bm y_t-R\delta\bm\lambda_t$ and Eq.~\eqref{eq:app_onsager_response} give $\dot{\bm q}_t=-L\bm q_t-R\dot{\bm\lambda}_t$.
Given the initial condition $\bm q_0$, we solve $\dot{\bm q}_t=-L\bm q_t-R\dot{\bm\lambda}_t$ to obtain~\cite{Miyake1959Relaxations}
\begin{align}
    \bm q_t
    &=e^{-Lt}\bm q_0
      -\int_0^t e^{-L(t-s)}R\dot{\bm\lambda}_s\dd s.
    \label{eq:app_onsager_history_response}
\end{align}
The deviation $\bm q_t$ consists of the initial contribution and the contributions from past driving. The first term on the right-hand side of Eq.~\eqref{eq:app_onsager_history_response} describes relaxation from the initial state, and the second gives the response to driving.

Differentiating the EPR in Eq.~\eqref{eq:app_onsager_dissipation_force} with respect to time and using Eq.~\eqref{eq:app_onsager_history_response}, we obtain
\begin{align}
    \frac{\dd}{\dd t}\dot\Sigma_t
    &=-2\bm q_t^{\mathsf T}L^2\bm q_t
      +2\dot{\bm y}_t^{\mathsf T}R\dot{\bm\lambda}_t.
    \label{eq:app_onsager_driven_identity}
\end{align}
The first term on the right-hand side of Eq.~\eqref{eq:app_onsager_driven_identity} represents the same relaxation as Eq.~\eqref{eq:app_onsager_decay_identity} for a fixed protocol, while the second term represents the contribution of the driving.

We relate the second term on the right-hand side of Eq.~\eqref{eq:app_onsager_driven_identity} to the correction in Theorem~\ref{thm:MN_driven}.
When the nonconservative force vanishes, $\bm\nabla\phi_t^{\rm MN}=\bm v_t=-D\sum_a q_a(t)\bm\nabla e_a$, and expanding the drift to first order gives $\partial_t\bm b_t=D\sum_{a,i}R_{ai}\dot\lambda_i(t)\bm\nabla e_a$.
Using the inner product in Eq.~\eqref{eq:weighted_inner_product} and Eq.~\eqref{eq:app_onsager_response}, we have
\begin{align}
    \langle\bm\nabla\phi_t^{\rm MN},\partial_t\bm b_t\rangle_{\rho_t}
    &=-\bm q_t^{\mathsf T}LR\dot{\bm\lambda}_t\\
    &=\dot{\bm y}_t^{\mathsf T}R\dot{\bm\lambda}_t.
    \label{eq:app_onsager_driving_inner_product}
\end{align}
The second term on the right-hand side of Eq.~\eqref{eq:app_onsager_driven_identity} therefore coincides with the driving term in Theorem~\ref{thm:MN_driven}.\par
Applying the estimate~\eqref{eq:app_onsager_quadratic_bound} to the first term on the right-hand side of Eq.~\eqref{eq:app_onsager_driven_identity}, we obtain
\begin{align}
    \frac{\dd}{\dd t}\dot\Sigma_t
    &\leq-2\kappa\dot\Sigma_t
      +2\langle\bm\nabla\phi_t^{\rm MN},\partial_t\bm b_t\rangle_{\rho_t}.
    \label{eq:app_onsager_driven_bound}
\end{align}
Thus, integrating Eq.~\eqref{eq:app_onsager_driven_bound} over time with the integrating factor $e^{2\kappa t}$ gives the linear-response limit of Eq.~\eqref{eq:MN_driven_integrated} in Theorem~\ref{thm:MN_driven}.

\subsection{Slow driving: Relation to expressions in terms of friction coefficients}
\label{app:Onsager_friction}

Finally, we examine the upper bound on the friction matrix obtained from Theorem~\ref{thm:MN_driven} in the slow-driving limit.
In addition to linear response at small amplitudes, we assume that driving occurs on a time scale much longer than the relaxation time and consider times after the initial relaxation.\par
We obtain the friction coefficient in this limit from the lag of the state behind the instantaneous equilibrium state.
In $\dot{\bm q}_t=-L\bm q_t-R\dot{\bm\lambda}_t$, $\dot{\bm q}_t$ is of higher order in the driving speed, so $\bm q_t\simeq-L^{-1}R\dot{\bm\lambda}_t$.
Substituting this into Eq.~\eqref{eq:app_onsager_dissipation_force} and denoting the friction matrix that gives the EPR by $\zeta$, we obtain
\begin{align}
    \dot\Sigma_t
    &\simeq\dot{\bm\lambda}_t^{\mathsf T}\zeta\dot{\bm\lambda}_t
    \label{eq:app_onsager_friction_epr}\\
    \zeta&=R^{\mathsf T}L^{-1}R.
    \label{eq:app_onsager_friction_definition}
\end{align}
In this limit, the EPR equals $\beta$ times the excess power to leading order~\cite{EspositoVanDenBroeck2011Landauer,ZhongDeWeese2024}.
The friction matrix $\zeta$ in Eq.~\eqref{eq:app_onsager_friction_definition} therefore corresponds to $\beta$ times the friction tensor for excess work in Refs.~\cite{SivakCrooks2012,SawchukSivak2026GlobalManifold}.

We next use the curvature lower bound to derive an upper bound on the friction matrix in Eq.~\eqref{eq:app_onsager_friction_definition}.
Equations~\eqref{eq:app_onsager_gap_spectral} and \eqref{eq:app_onsager_gap_bound} give $L^{-1}\leq r_{\rm gap}^{-1}I\leq\kappa^{-1}I$, from which we obtain
\begin{align}
    \zeta
    &\leq\frac{R^{\mathsf T}R}{r_{\rm gap}}
    \label{eq:app_onsager_friction_gap}\\
    &\leq\frac{R^{\mathsf T}R}{\kappa}.
    \label{eq:app_onsager_friction_bound}
\end{align}
Here, $(R^{\mathsf T}R)_{ij}=\int\rho_0^{\rm eq}(\partial_{\lambda_i}\ln\rho_{\bm\lambda}^{\rm eq})(\partial_{\lambda_j}\ln\rho_{\bm\lambda}^{\rm eq})\dd\bm x$ is the Fisher information matrix with respect to the parameters of the family of equilibrium states.
Equation~\eqref{eq:app_onsager_friction_gap} bounds the friction in terms of the sensitivity of the equilibrium state and the longest relaxation time, while Eq.~\eqref{eq:app_onsager_friction_bound} replaces this relaxation time with an upper bound guaranteed by the curvature.

The correspondence with Theorem~\ref{thm:MN_driven} follows by evaluating Eq.~\eqref{eq:app_onsager_driven_bound} in the same limit of slow driving.
We use $\dot{\bm y}_t\simeq R\dot{\bm\lambda}_t$ on the right-hand side of Eq.~\eqref{eq:app_onsager_driving_inner_product} and substitute Eq.~\eqref{eq:app_onsager_friction_epr} into the first term on the right-hand side of Eq.~\eqref{eq:app_onsager_driven_bound}.
Since $\dd\dot\Sigma_t/\dd t$ is of higher order in the driving speed, the leading terms satisfy
\begin{align}
    \kappa\dot{\bm\lambda}_t^{\mathsf T}\zeta\dot{\bm\lambda}_t
    &\leq\dot{\bm\lambda}_t^{\mathsf T}R^{\mathsf T}R\dot{\bm\lambda}_t.
    \label{eq:app_onsager_friction_from_driven}
\end{align}
Applying Eq.~\eqref{eq:app_onsager_friction_from_driven} for an arbitrary direction of driving gives Eq.~\eqref{eq:app_onsager_friction_bound}.
Thus, for slow driving, the linear-response limit of Theorem~\ref{thm:MN_driven} can also be interpreted as an upper bound on the friction matrix [Eq.~\eqref{eq:app_onsager_friction_bound}].

\section{Numerical methods}
\label{app:numerical_methods}

We use the same numerical procedure for all examples in
Sec.~\ref{sec:examples}.
We solve the Fokker--Planck equation in the coordinates
$\bm z=\bm x-\bm c_t$, where $\bm c_t$ is the trap center.
The drift in these coordinates is
$\bm b_t(\bm z+\bm c_t)-\dot{\bm c}_t$,
and the flux through the boundary of the computational domain
is set to zero.
Spatial discretization uses the Scharfetter--Gummel finite
volume method~\cite{HeidaKantnerStephan2021}, and time integration
uses the three-stage, third-order strong-stability-preserving Runge--Kutta method~\cite{GottliebShu1998}.
To preserve nonnegativity, the time step is at most $0.9$ times the reciprocal of an upper bound on the total outgoing rate from any cell.

We use uniform grids on $[-8,8]$ in the one-dimensional system and
$[-6,6]^2$ in the two-dimensional systems.
For each case, we solve the Fokker--Planck equation independently
on two grids, one with spacing $h=1/8$ and the other with spacing
$h/2=1/16$.

The two grid spacings are used to reduce the leading spatial
discretization error by applying Richardson
extrapolation~\cite{RichardsonGaunt1927} to observables
computed from separate evolutions on the two grids.
For an observable $Q$, let $Q_h$ and $Q_{h/2}$ denote its numerical values
at grid spacing $h$ and $h/2$, respectively.
The extrapolated value is
\begin{align}
    Q_{\rm ext}
    &=\frac{4Q_{h/2}-Q_h}{3}.
    \label{eq:numerical_Richardson}
\end{align}
If the spatial error has an expansion in even powers of $h$
starting at $O(h^2)$, Eq.~\eqref{eq:numerical_Richardson}
eliminates the leading term and yields an $O(h^4)$ spatial error.
This procedure is applied to the EPRs, the mean position,
the driving inner product
$\langle\bm\nabla\phi_t^{\rm MN},
\partial_t\bm b_t\rangle_{\rho_t}$,
and the driving norm $\|\partial_t\bm b_t\|_{\rho_t}$.
The derivative $\partial_t\bm b_t$ is evaluated analytically
at fixed $\bm x$.

For the moving trap, the coefficient specifying its initial
displacement is determined by Brent's method~\cite{Brent1973}
so that the initial mean position is zero.
Observables are recorded at intervals of $0.01$, with internal time steps satisfying the condition above.

The EPR is evaluated from the current in the original coordinates.
Writing the current in the translated coordinates as
$\bm J_t^{\rm rel}$, we first restore
$\bm J_t(\bm z+\bm c_t)
=\bm J_t^{\rm rel}(\bm z)
+{\rho_t(\bm z+\bm c_t)\dot{\bm c}_t}$.
The MN excess velocity is then obtained by solving the discrete
equation corresponding to
\begin{align}
    \bm\nabla\cdot
    \bigl(\rho_t\bm\nabla\phi_t^{\rm MN}\bigr)
    &=\bm\nabla\cdot\bm J_t.
    \label{eq:numerical_MN_projection}
\end{align}
We use differences between adjacent cells for the gradient
and their arithmetic mean for the density at each face.
The additive constant in $\phi_t^{\rm MN}$ is fixed at one cell.
We solve the resulting linear system using a sparse direct solver.
For the spatial integrals defining the EPRs, we use weighted sums of
squared velocity components normal to the cell faces, with weights
given by the density at each face multiplied by the cell volume $h^d$.

The upper bounds in Theorems~\ref{thm:MN_autonomous}
and~\ref{thm:MN_driven} and
Corollary~\ref{cor:MN_protocol_bound} are computed from
the extrapolated initial excess EPR and driving terms,
with the time integrals evaluated by {cumulative integration
using Simpson's rule}~\cite{Cartwright2017}.

For harmonic potentials, an additional comparison uses the independently computed evolution of the Gaussian mean and the known covariance.
The maximum absolute error in the extrapolated MN excess EPR is below $6\times10^{-5}$ at the sampled times.

\providecommand{\bibfeedbackchange}[1]{#1}
\end{document}